\documentclass{NS-preprint}
\usepackage{amsmath}
\usepackage{amssymb,mathtools,bm}
\usepackage{booktabs}
\usepackage{microtype}
\usepackage[dvipsnames]{xcolor}

\usepackage{amsmath}
\usepackage{amssymb,mathtools,bm}
\usepackage{booktabs}
\usepackage{microtype}
\newcommand{\bu}{\bm{u}}
\newcommand{\bx}{\bm{x}}
\newcommand{\by}{\bm{y}}
\newcommand{\bU}{\bm{U}}
\newcommand{\bv}{\bm{v}}

\newcommand{\bw}{\bm{w}}
\newcommand{\bom}{\bm{\omega}}
\newcommand{\bff}{\bm{f}}
\newcommand{\be}{\bm{e}}
\numberwithin{equation}{section}

\usepackage[dvipsnames]{xcolor}

\newcommand{\rem}[1]{}

\lefttitle{P. K. Newton, J. D. Gibbon and K. R. Sreenivasan}
\righttitle{}
\title{\large Recent AI Constructions of Navier--Stokes Singularities Viewed in the Light of Classical Vortex Dynamics} 
\author{P.~K. Newton\aff{1} \and J. D. Gibbon\aff{2} \and K. R. Sreenivasan\aff{3}}
\affiliation{\aff{1}Departments of Aerospace \& Mechanical Engineering and  Mathematics, University of Southern California, 
Los Angeles, CA 90089-1191
\aff{2}Department of Mathematics, Imperial College London, London SW7 2AZ
\aff{3}Tandon School of Engineering, Physics Department, and The Courant Institute, New York University, NY 10012}
\corresau{P. K. Newton, \email{newton@usc.edu}}

\rem{
\setcounter{tocdepth}{2}
\title{\textbf{\large Recent AI Constructions of Navier--Stokes Singularities\\Viewed in the Light of Classical Vortex Dynamics}
}
\vspace{3mm}
\author{\textbf{P.~K. Newton}\footnote{Corresponding author. email \,: newton@usc.edu}\\{\small Departments  of Aerospace \& Mechanical Engineering and  Mathematics}\\{\small University of Southern California}\\{\small Los Angeles, CA 90089-1191}\and \textbf{J.~D. Gibbon}\footnote{email\,: j.d.gibbon@imperial.ac.uk}\\{\small Department of Mathematics}\\{\small Imperial College London,}\\{\small London SW7 2AZ, UK}\and \textbf{K.~R. Sreenivasan}\footnote{email\,: katepalli.sreenivasan@nyu.edu}\\{\small Tandon School of Engineering, Physics Department, and The Courant Institute}\\{\small New York University}\\{\small New York, NY 10012}}
}

\begin{document}
\makeatletter
\renewcommand{\NAT@spacechar}{\hspace{0.15em}}
\makeatother
\maketitle
\pagestyle{plain}
\thispagestyle{plain}
\begin{abstract}
The recent OpenAI construction of finite-time
singular behavior of the three-dimensional
incompressible Navier--Stokes equations with
smooth external forcing and finite kinetic
energy raises fundamental questions about
the mechanisms of singularity formation.
We develop a fluid-mechanical interpretation
of this construction in the context of
classical vortex dynamics, tracing the
progression from the Burgers vortex through
dynamically stretched vortices and singular
strain in idealized infinite-energy flows.
This progression highlights the challenge
of embedding singular dynamics within a
globally finite-energy flow.
We examine four distinctive features\,:
(i) anisotropic concentration of a leading order
axisymmetric core; (ii) unbounded velocity
accompanied by sufficiently rapid spatial
contraction to maintain finite kinetic
energy; (iii) non-axisymmetric oscillations
in an active annular region whose quadratic 
correlations transport momentum to 
the core; and (iv) an exterior 
pure-swirl diffusion solution.
Elementary, exactly incompressible model
flows illustrate these mechanisms and
the corrections needed to maintain smooth
external forcing. We interpret the OpenAI
construction as an inverse problem in which
velocity and forcing are engineered together,
and contrast it with the recently announced
unforced construction of Alp\"oge and
Buckmaster, which employs computer-assisted
methods and discrete self-similarity to
claim finite-time blow-up from smooth
initial data. We discuss the possible
implications of these developments for
turbulence and consider whether simpler,
more physically transparent mechanisms
of singularity formation might exist.
\end{abstract}



\section{Introduction}\label{sec:intro}


\subsection{Purpose and scope}\label{subsec:scope}

The possibility of finite-time singularity formation
in the three-dimensional incompressible Navier--Stokes
equations remains one of the central questions in 
mathematical fluid mechanics and is famously formulated 
in the Navier--Stokes Millennium
Prize Problem \citep{Fefferman2006,Doering2009,RRS2016,BV2019}. 
At its heart lies the competition between nonlinear vortex
stretching, which can amplify vorticity and generate
increasingly small spatial scales, and viscous
diffusion, which opposes the growth of velocity
gradients.  The recent OpenAI construction 
proposes a finite-time singularity with smooth
external forcing and finite kinetic energy,
providing a new setting in which to examine
this competition \citep{OpenAI2026}. 
The subsequent announcement by \citet{AB2026a}
of the construction of a finite-time singularity 
for the \textit{unforced} equations
introduces a markedly different approach and, 
perhaps more surprisingly, suggests that viscosity 
alone cannot always prevent singularity formation. 
Although both claims await independent
validation, they contain mathematical
structures and possible physical mechanisms
that merit investigation. Our primary purpose
is to develop a fluid-mechanical interpretation
of these AI constructions, while placing them
in the broader context of existing developments
in singularity formation.

In physical flows, turbulence is often generated
through interactions with boundaries, while
theoretical and numerical studies frequently
consider externally forced flows, in 
which a forcing $\bff$ is applied on a periodic
domain to sustain statistically stationary
turbulence. The mathematical questions
associated with smooth external forcing
are distinct from those of the unforced
initial-value problem. In general, theories 
of singularity formation ignore 
the role of physical boundaries.


A useful starting point is to distinguish the
forward and inverse approaches to the forced
Navier--Stokes equations. In the conventional
forward problem, one prescribes an initial velocity
field and an external force, then determines the
subsequent evolution. This is the viewpoint of
a fluids experimentalist who might stir an initially
quiescent fluid and observe the development of
vortices, instabilities, and turbulence. The OpenAI
construction proceeds in the opposite direction:
a velocity field with prescribed singular behavior
is designed, and its unbalanced residual terms are 
arranged to remain as a smooth external force.
The velocity and forcing are therefore engineered
together. 

The mathematical difficulty is readily identified.
Given a sufficiently smooth, divergence-free
velocity field $\bu(\bx,t)$ and pressure
$p(\bx,t)$, one may formally define the
momentum residual
\begin{equation}
\mathcal R[\bu,\,p]
= \partial_t\bu
+(\bu\cdot\nabla)\bu
+\nabla p-\nu\Delta\bu\,,
\label{eq:introduction_residual}
\end{equation}
and set $\bff=\mathcal R[\bu,\,p]$.
The prescribed fields then satisfy the forced
Navier--Stokes equations by construction.
However, if the velocity becomes unbounded
at a finite time $T$, its momentum residual
will generally become singular as well.
The challenge is to arrange cancellations
among the singular residuals so that
the resulting force extends smoothly through
the singular time, as required by the forced
breakdown formulation of the Millennium
Problem \citep{Fefferman2006}.

A second difficulty concerns the kinetic energy.
An unbounded velocity is compatible with finite
energy only if the intense motion is sufficiently
localized. The recent construction accomplishes
this through anisotropic concentration: to 
the leading-order, it contracts radially and axially
at different rates, with its volume decreasing
rapidly enough that its contribution to kinetic
energy tends to zero despite the growing velocity.
This is consistent with incompressibility because
the shrinking region of intense motion is not
a material volume.

Such extreme concentration also raises questions
about the physical range of validity of the
incompressible continuum approximation. As
velocity differences approach the speed of sound,
compressibility will become important, while
sufficiently small spatial scales may require
a description beyond continuum mechanics.
Thus the mathematical possibility of singularities 
within the incompressible equations should not
be confused with the physical realization of
infinite velocities in an actual fluid.

\subsection{The context of the OpenAI construction}
\label{subsec:context}

Before placing the OpenAI construction in the context
of classical vortex mechanics, it is useful to review
several recent mathematical developments and earlier
numerical investigations of potential singularity
formation.

The mathematical foundations of this subject
go back to \citet{Leray1934}, who established
the global existence of finite-energy weak
solutions of the three-dimensional Navier--Stokes
equations, although their uniqueness and
regularity remained unresolved. 
\citet{Prodi1959},  \citet{Serrin1963}, 
\citet{Lady1969}, 
\citet{ESS2003} and \citet{BV2019} subsequently 
made fundamental contributions to this theory, as 
did  \citet{Foias1972} and \citet{FoiasProdi1976}
in the context of the statistical theory of 
two-dimensional turbulence\,: see also 
\citet{CF1988,FMRT2001,RRS2016} and \citet{Bed2022}.
These classical developments established
the distinction between the existence of
weak solutions and the persistence of smooth
solutions, a distinction central to the
recent singularity constructions.
Much of the recent progress in 
constructing finite-time singularities 
under external forcing builds on the 
pioneering work of \citet{CMZ-2023} in 
which they established finite-time 
singularity formation for the three-dimensional 
incompressible Euler equations under rough 
external forcing, with related developments 
reported in
\citet{CMZ-Zh-2025,CMZ-Zh-2026} and \citet{ABC2026IPM}.
Together with the OpenAI construction, 
recent mathematical developments have 
resulted in the extension by \citet{ABC2026b} 
of the C\'ordoba--Mart\'inez-Zoroa  
mechanism to the unforced Euler equations, 
in parallel with the announcement by \citet{AB2026b} 
of axisymmetric Euler vorticity blow-up with swirl 
under smooth forcing, but with bounded velocity. 
The article by \citet{Hou2026} places the OpenAI
Navier--Stokes construction within the broader
mathematical and numerical literature on regularity
and singularity formation in the Euler and
Navier--Stokes equations, with particular emphasis
on the role of smooth external forcing. It also
provides an extensive bibliography of related work.
See also the separate informal remarks by 
Vicol and Novack in \citet{Serfaty2026}.

\citet{Constantin2026} and  \citet{Kukavica2026} 
have identified several essential mathematical
ingredients of the OpenAI construction, including
the central role of axisymmetry in its leading-order
flow. The importance of symmetry in potential 
singularity formation has 
a much longer history. Early numerical investigations 
by 
\citet{Kida1985} and 
\citet{Pumir1992}, followed by 
\citet{Grauer1998} and 
\citet{Pelz1997,Pelz2001}, explored the development
of intense vortex structures and possible singular
behavior in highly symmetric or axisymmetric
configurations. Such geometrical organization
has remained an important theme in numerical
and analytical studies of the Euler and
Navier--Stokes equations; see 
\citet{Hou2022,Hou2026} for further discussion
and references. More recently, 
\citet{Elgindi2021a} rigorously established
finite-time singularity formation for
axisymmetric Euler flows without swirl,
starting from velocity fields of class
$C^{1,\alpha}$ for sufficiently small
$\alpha>0$. Related results concerning
the stability of this singular behavior
were obtained by 
\citet{Elgindi2021b}.

\subsection{The unforced Navier--Stokes singularity 
and other developments}\label{subsec:unforced}

In \S\ref{subsec:scope} we referred to 
the announcement by \citet{AB2026a} of a
computer-assisted construction of finite-time
singularity for the unforced three-dimensional
Navier--Stokes equations. This is an entirely 
different problem from the OpenAI forced 
Navier-Stokes construction. They started 
with smooth, finite-energy initial data on $\mathbb R^3$
and smooth periodic initial data on $\mathbb T^3$.
Their approach combines the numerical certification
of a discretely self-similar solution with an
analytical argument establishing blow-up from
suitably chosen initial conditions. If validated,
this result would disprove the global regularity
statements (A) and (B) of the Clay Millennium
Problem and establish the corresponding breakdown
alternatives (C) and (D) \citep{Fefferman2006}. 
At the time of this writing,
the computational certificate essential to the
proof has not yet been publicly released. 
The proof by 
\citet{ABC2026b} of singularity formation in 
solutions of the unforced three-dimensional 
Euler equations from smooth periodic initial 
data is a parallel development. Their construction 
uses successive amplification of localized Craik--Criminale 
waves \citep{Craik1986} to produce unbounded
vorticity while maintaining bounded velocity.
Unlike the concentrating-core mechanism considered 
by OpenAI, singularity formation arises through a
multiscale cascade of increasingly fine
oscillatory structures. 

Prominent in the proof of an unforced Euler singularity by 
\citet{ABC2026b} is the Beale-Kato-Majda (BKM) Theorem
which was originally proved for the Euler equations 
but is also valid for the Navier--Stokes equations 
\citep{BealeKatoMajda1984}. The result is  simple 
enough to state here. From initial data $u_{0} 
\in H^{s}$ for $s > 5/2$, suppose there exists a 
smooth solution of the Euler/Navier-Stokes equations 
which loses regularity at a time $t=T$, then
\begin{equation}\label{BKMthm}
\int_{0}^{T}\|\bom\|_{\infty}dt = \infty\,.
\end{equation} 
A corollary is this\,: suppose 
$\int_{0}^{T}\|\bom\|_{\infty}dt < \infty$ 
for every $T>0$, then the solution remains 
regular in $0 \leq t \leq T$. 
The power of this criterion lies in its 
simplicity since only one quantity needs 
to be monitored. Both \citet{ABC2026b} 
and \citet{AB2026b} record that the integral 
in \eqref{BKMthm} indeed blows up in their 
calculations. Moreover, in a series of papers, 
\citet{CF1993,Constantin1994} and \citet{CFM1996} have 
widened this idea by exploring the concept of 
the direction of vorticity. \eqref{BKMthm} 
contains no geometric information about how 
vortex lines behave in an intense vortical 
region. In such a region, they were able to 
establish a set of technical criteria on the 
relative angles at which vortex lines must lie 
to avoid singularity formation. More specifically, 
if the direction of the vorticity field remains 
sufficiently smooth (Lipschitz continuous) 
in regions where vorticity is large and the 
velocity remains bounded, vortex stretching 
is depleted and blowup cannot occur\,: see 
also \citet{DHY2005} and \citet{Kerr2013}.


\subsection{Principal challenges in the OpenAI and unforced constructions}

We begin by stepping back from the technical functional properties of 
singular solutions to discuss elementary stretched-vortex theory. The 
Burgers vortex \citep{Burgers1948} provides an exact Navier--Stokes solution 
in which radial inflow, axial stretching, and viscous diffusion maintain a steady 
concentrated vortex. 
\citet{Lundgren1982} generalized this picture to 
time-dependent strain, while subsequent work on dynamically stretched vortices
introduced spatially varying strain governed by the fluid dynamics and demonstrated 
singular behavior within restricted, idealized classes of flows 
\citep{BuntinePullin1989,MoffattKidaOhkitani1994,GibbonFokasDoering1999,OhkitaniGibbon2000,
Constantin2000,GibbonMooreStuart2003}. These classical constructions exhibit 
several ingredients 
that reappear in the recent OpenAI singularity\,; amplified strain, shrinking 
transverse scales and strong vorticity growth. However, the principal limitation of 
these classical constructions is global\,; their associated strain fields 
typically extend indefinitely along a distinguished direction, producing 
infinite-energy velocity fields. The principal challenge, therefore, is to 
understand how to preserve the local concentrating mechanisms while embedding 
them within a globally finite-energy solution. The OpenAI construction addresses 
this problem through a three-region architecture consisting
of a concentrating core, an active annulus, and
a regular exterior. 
\par\medskip
\begin{itemize}\itemsep 0mm
\item The leading-order core is
axisymmetric (although not globally axisymmetric) with swirl and contains the singular
dynamics. 
\item The annulus deliberately
introduces non-axisymmetric oscillations (at increasingly small scales 
at increasing radius) whose
quadratic correlations transport momentum and
compensate the residual stresses of the
concentrating background. 
\item The exterior completes
the globally finite-energy flow with a pure-swirl diffusion solution. 
\end{itemize}
The annulus therefore performs an active dynamical role,
rather than merely providing a smooth transition
between the core and exterior. An important distinction 
is that anisotropic concentration does not itself imply
non-axisymmetry. Nor do the oscillatory corrections
arise spontaneously from an instability of the
axisymmetric background. They are introduced
deliberately to generate the required nonlinear
momentum transport. This raises the question
of whether anisotropy and non-axisymmetry are
essential to singularity formation or are
features of this particular construction. To 
clarify these mechanisms, in this paper we develop two
 incompressible model flows that shed light on the OpenAI construction but in a significantly more elementary manner. 

The first model is an axisymmetric Gaussian flow
with swirl that reproduces the characteristic
anisotropic length scales, velocity and vorticity
growth rates, and finite-energy scaling of the
concentrating core (\S\ref{sec:kinematic_concentration_model}). 
This model illustrates how singularity 
formation in the Navier-Stokes equations is reflected 
in the properties of the $L^{3}$-norm $\|\bu\|_{L^3}$\,: 
if $\bu$ is (un)bounded at a time $T$ then this 
norm is correspondingly (un)bounded. \citet{ESS2003} 
demonstrated that this property is pertinent to the 
Navier-Stokes equations and is not applicable to 
the Euler equations. These properties are reflected in
the Gaussian model of \S\ref{sec:kinematic_concentration_model}. 
Take $\tau = T - t$, then the radial and azimuthal length 
scales, $\ell_{r}$ and $\ell_{z}$ respectively scale as 
\begin{equation}\label{gcore1}
    \ell_{r} \sim \tau^{1/2}\,,\qquad \ell_{z} \sim \tau^{1/2 -h}
\end{equation}
where $h$ is a small positive parameter. The core energy (based 
on the $L^2$-norm) scales as $E \sim \tau^{1/2 - 3h}$. The 
Gaussian model in \S\ref{sec:kinematic_concentration_model} 
illustrates how anisotropic concentration 
affects the hierarchy of $L^p$-norms for $p\geq 2$. 
Combining the characteristic velocity amplitude with 
the shrinking volume of intense motion shows that 
$\|\bu\|_{L^3}\sim \tau^{-4h/3}$ which tends to infinity 
as $t\to T$ for any $h>0$. In contrast, the core energy 
$E$ remains finite for $h$ lying in the range $O < h < 1/6$. 
In fact, the OpenAI construction considers $h$ in the 
range $0 < h < 10^{-2}$.

The second model flow is a localized non-axisymmetric oscillatory 
flow whose quadratic correlations transport azimuthal
and axial momentum despite its vanishing azimuthal mean velocity 
(\S\ref{subsec:annular-model}).  We also use the
second model to demonstrate cancellation
of prescribed annular momentum residuals.
Neither model is asserted to satisfy the
complete Navier--Stokes momentum equations
with smooth forcing; their purpose is to
isolate and clarify the underlying physical mechanisms.

The distinction between engineered and
physically natural forcing remains important.
In conventional turbulence theory, energy
is often injected at relatively large
spatial scales, with nonlinear interactions
generating progressively smaller scales
\citep{Doering2009,Frisch1995,Sreenivasan1997,Jim2000,Jim2025,SY2021,PKY2018,PKY2025}.
Here, by contrast, the forcing is designed
as part of the prescribed singular evolution.
Its smoothness is mathematically essential,
but does not establish that the same
singularity could arise under independently
specified forcing. This distinction motivates
our later discussion of more physically
natural routes to singularity formation.

Finally, an important question concerning
the recently announced unforced construction
\citep{AB2026a} is the geometry of vortex
lines near the developing singularity.
This highlights the importance of vorticity
direction and geometrical coherence in
controlling vortex stretching and regularity
\citep{CF1993,Constantin1994,CFM1996}.
A distinctive feature of the unforced
construction is its discrete, or stroboscopic,
self-similarity, in which the rescaled flow
reproduces itself, up to a possible spatial
symmetry, at successive intervals of
logarithmic time. Unlike a continuously
self-similar flow, the rescaled vortex
geometry can evolve nontrivially within
each similarity cycle. Whether singularity
formation involves a breakdown of directional
coherence of vorticity, a recurring sequence of vortex
stretching and geometrical reorganization,
or some other mechanism, remains an
interesting open question. We return to
this issue in \S11.

\subsection{Organization of the paper} 

We start by writing the governing equations 
in cylindrical coordinates in \S\ref{sec:NS}. 
The following two sections \S\ref{sec:Burgers} and 
\S\ref{BeyondBurgers} trace the development of 
stretched-vortex theory from Burgers and Lundgren 
to dynamically evolving and singular strain. 
Then, \S\ref{sec:physical_picture} examines the 
physical structure of the concentrating core and 
introduces our incompressible Gaussian model based 
on the OpenAI construction in which the respective 
radial and axial scalings $\ell_{r}$ and $\ell_{z}$ 
are distinguished as in \eqref{gcore1} with the 
introduction of the small parameter $h>0$.
The next section \S\ref{sec:leading_core} 
discusses the leading-order similarity profiles 
and momentum residuals for the core developed by 
\citet{LeiRen2026a}. The leading order terms in 
these co-ordinates are consistent with the scalings 
advertised previously in \S\ref{sec:physical_picture}. 
After \S\ref{sec:leading_core}, 
\S\ref{sec:global_embedding} examines the global 
core--annulus--exterior architecture with comparisons made 
in the exterior region (\S\ref{sec:exterior_flow}) to a different, 
more well-known pure swirl-flow, the Lamb-Oseen vortex. This 
is followed by \S\ref{sec:8} which
develops the oscillatory momentum-transport model. 
In \S\ref{sec:physical_implications} we discuss the physical 
implications of external forcing and the possible relevance
to turbulence. The discussion in \S\ref{sec:discussion} 
considers a variety of topics. The question is posed whether
simpler constructions or more dynamically natural singularity 
mechanisms might exist. Additionally it re-frames 
the problem in terms of infinite-dimensional control 
theory. In \S\ref{sec:unforced_construction} 
the unforced singular 
solution and its periodic evolution as a repeated 
sequence of concentration and amplification is 
discussed in terms of classical parametric
amplification mechanisms. The question of how these 
results are related to the phenomenon of intermittency 
in turbulence is  raised in \S\ref{sec:turbulence}.

Our objective is not to reproduce or independently
validate the technical proof, nor to propose
a universal mechanism of Navier--Stokes
singularity formation. Rather, we seek to
identify the physical ideas underlying one
particular construction and clarify the
mathematical and fluid-mechanical questions
it opens for future investigation.

\section{The Navier-Stokes equations in cylindrical coordinates}\label{sec:NS}

We begin by fixing notation for the three-dimensional
incompressible Navier--Stokes equations. In Cartesian
coordinates $\bm{x}=(x_1,x_2,x_3)$, with velocity
$\bu=(u_1,u_2,u_3)$, pressure $p$, kinematic viscosity
$\nu>0$, and external force $\bff$, the equations are
\begin{equation}
\partial_t\bu+(\bu\cdot\nabla)\bu
=
-\nabla p+\nu\Delta\bu+\bff,
\qquad
\nabla\cdot\bu=0.
\label{eq:NS-cart}
\end{equation}
The constant density has been absorbed into the
pressure and forcing \citep{DoeringGibbon1995}.
Setting $\nu=0$ gives the corresponding
inviscid Euler equations, in which
vortex stretching and nonlinear transport
act without the regularizing influence
of viscous diffusion. The four versions of 
the Millennium problem statement all require 
$\nu > 0$ \citep{Clay2006}.

Because the classical stretched-vortex models and
the recent concentrating core are naturally described
relative to a distinguished vortex axis, cylindrical
coordinates are particularly useful. We write
\begin{equation}
x=r\cos\theta,\qquad y=r\sin\theta,
\end{equation}
and
\begin{equation}
\bu=u_r\be_r+u_\theta\be_\theta+u_z\be_z,
\qquad
\bff=f_r\be_r+f_\theta\be_\theta+f_z\be_z.
\end{equation}
The incompressibility condition becomes
\begin{equation}
\frac{1}{r}\partial_r(ru_r)
+\frac{1}{r}\partial_\theta u_\theta
+\partial_z u_z=0.
\label{eq:div-cyl}
\end{equation}
With
\begin{equation}
\Delta_c=
\partial_r^2+\frac{1}{r}\partial_r
+\frac{1}{r^2}\partial_\theta^2+\partial_z^2
\end{equation}
denoting the scalar cylindrical Laplacian,
the momentum equations are
\begin{align}
\left(\partial_t + u_r\partial_r + \frac{u_\theta}{r}\partial_\theta + u_z\partial_z \right)u_{r}
-\frac{u_\theta^2}{r}
&=
-\partial_rp
+\nu\left(\Delta_cu_r-\frac{u_r}{r^2}
-\frac{2}{r^2}\partial_\theta u_\theta\right)+f_r
\label{eq:NS-r}\\
\left(\partial_t + u_r\partial_r + \frac{u_\theta}{r}\partial_\theta + u_z\partial_z \right)u_\theta 
+ \frac{u_ru_\theta}{r}
&=
-\frac{1}{r}\partial_\theta p
+\nu\left(\Delta_cu_\theta-\frac{u_\theta}{r^2}
+\frac{2}{r^2}\partial_\theta u_r\right)+f_\theta
\label{eq:NS-theta}\\
\left(\partial_t + u_r\partial_r + \frac{u_\theta}{r}\partial_\theta + u_z\partial_z \right) u_z
&=
-\partial_zp+\nu\Delta_cu_z+f_z.
\label{eq:NS-z}
\end{align}
Much of the stretched-vortex discussion below
concerns axisymmetric flows with swirl, for which
\begin{equation}
\partial_\theta(\,\cdot\,)=0,
\qquad
u_\theta\not\equiv0.
\label{eq:axisym-swirl}
\end{equation}
The incompressibility condition reduces to
\begin{equation}
\frac{1}{r}\partial_r(ru_r)+\partial_z u_z=0,
\label{eq:axisym-div}
\end{equation}
and the momentum equations become
\begin{align}
\partial_tu_r+u_r\partial_ru_r
+u_z\partial_zu_r-\frac{u_\theta^2}{r}
&=
-\partial_rp+\nu\left(
\partial_r^2u_r+\frac1r\partial_ru_r
-\frac{u_r}{r^2}+\partial_z^2u_r\right)+f_r,
\label{radmom1}\\
\partial_tu_\theta+u_r\partial_ru_\theta
+u_z\partial_zu_\theta+\frac{u_ru_\theta}{r}
&=
\nu\left(
\partial_r^2u_\theta+\frac1r\partial_ru_\theta
-\frac{u_\theta}{r^2}+\partial_z^2u_\theta
\right)+f_\theta,
\label{eq:axisym-theta}\\
\partial_tu_z+u_r\partial_ru_z+u_z\partial_zu_z
&=
-\partial_zp+\nu\left(
\partial_r^2u_z+\frac1r\partial_ru_z
+\partial_z^2u_z\right)+f_z.
\label{eq:axisym-z}
\end{align}
Since our emphasis is on vortex dynamics, we
introduce the vorticity field
\citep{DoeringGibbon1995,Newton2001},
\begin{equation}
\bom=\nabla\times\bu.
\label{eq:vorticity-definition}
\end{equation}
For an axisymmetric flow with swirl,
\begin{equation}
\omega_r=-\partial_z u_\theta,\qquad
\omega_\theta=\partial_z u_r-\partial_r u_z,
\qquad
\omega_z=\frac{1}{r}\partial_r(ru_\theta).
\label{eq:axisym-vorticity}
\end{equation}
Taking the curl of \eqref{eq:NS-cart} gives
\begin{equation}
\partial_t\bom+(\bu\cdot\nabla)\bom
=
(\bom\cdot\nabla)\bu+\nu\Delta\bom
+\nabla\times\bff.
\label{eq:vorticity}
\end{equation}
The term $(\bom\cdot\nabla)\bu$ describes
vortex stretching and tilting and will be
central throughout. It vanishes identically
for two-dimensional incompressible flow; see
e.g., \citet{Newton2001}. 
\noindent
The external force enters the vorticity
equation only through its curl. Consequently,
the vorticity forcing is divergence-free,
\begin{equation}
\nabla\cdot(\nabla\times\bff)=0,
\end{equation}
while any irrotational component of $\bff$
can be absorbed into the pressure without
directly generating vorticity. If the force
and its spatial derivatives remain uniformly
bounded, its  curl remains bounded even as
the vorticity becomes singular. Thus the
unbounded vorticity in the recent construction
cannot be attributed to a singular external
vorticity source; its amplification must arise
through the internal dynamics of the flow,
including vortex stretching, tilting, and
transport in competition with viscous diffusion.

The cylindrical equations also make several
important physical mechanisms explicit.
In the radial momentum equation, the terms
\[
u_r\partial_r u_r
\qquad\text{and}\qquad
-\frac{u_\theta^2}{r}
\]
represent radial advection and the inward
centripetal acceleration associated with
azimuthal motion. In a swirling vortex,
the latter is balanced in part by the
radial pressure gradient. In the  azimuthal 
equation (\ref{eq:axisym-theta}), the two terms
\[
u_r\partial_r u_\theta+\frac{u_ru_\theta}{r}
\equiv
\frac{u_r}{r}\partial_r(ru_\theta)
\]
show how radial motion transports the
specific angular momentum
\begin{equation}
\Gamma=ru_\theta.
\label{eq:specific-angular-momentum}
\end{equation}
For inward radial motion, $u_r<0$,
this provides the familiar spin-up
mechanism by which azimuthal velocity
can increase as fluid approaches the
axis. Axial transport enters through
$u_z\partial_z u_i$, $i=r,\theta,z$,
and becomes particularly important
when the radial and axial length
scales differ.

In vorticity variables, stretching
and tilting are contained in
$(\bom\cdot\nabla)\bu$.
The component parallel to $\bom$
changes the vorticity magnitude,
while the perpendicular component
changes its direction. For the
classical Burgers vortex
\citep{Burgers1948},
\[
\bom=\omega_z(r)\be_z,
\]
and the stretching contribution
reduces to
\[
\omega_z\partial_z u_z=2C\omega_z.
\]
More general stretched vortices
possess several nonzero vorticity
components, so stretching and
tilting become coupled through
the full velocity-gradient tensor.

Finally, viscosity acts through
both radial and axial derivatives.
At characteristic length scales
$\ell_r$ and $\ell_z$,
\[
\nu\partial_r^2\bom
\sim\nu\frac{\bom}{\ell_r^2},
\qquad
\nu\partial_z^2\bom
\sim\nu\frac{\bom}{\ell_z^2}.
\]
For the classical Burgers vortex,
only the radial scale enters the
stretching--diffusion balance.
In the recent concentrating
construction, the radial and
axial scales shrink at different
rates, producing an anisotropic
viscous balance.

\begin{figure*}
\centering
\includegraphics[width=0.80\linewidth]{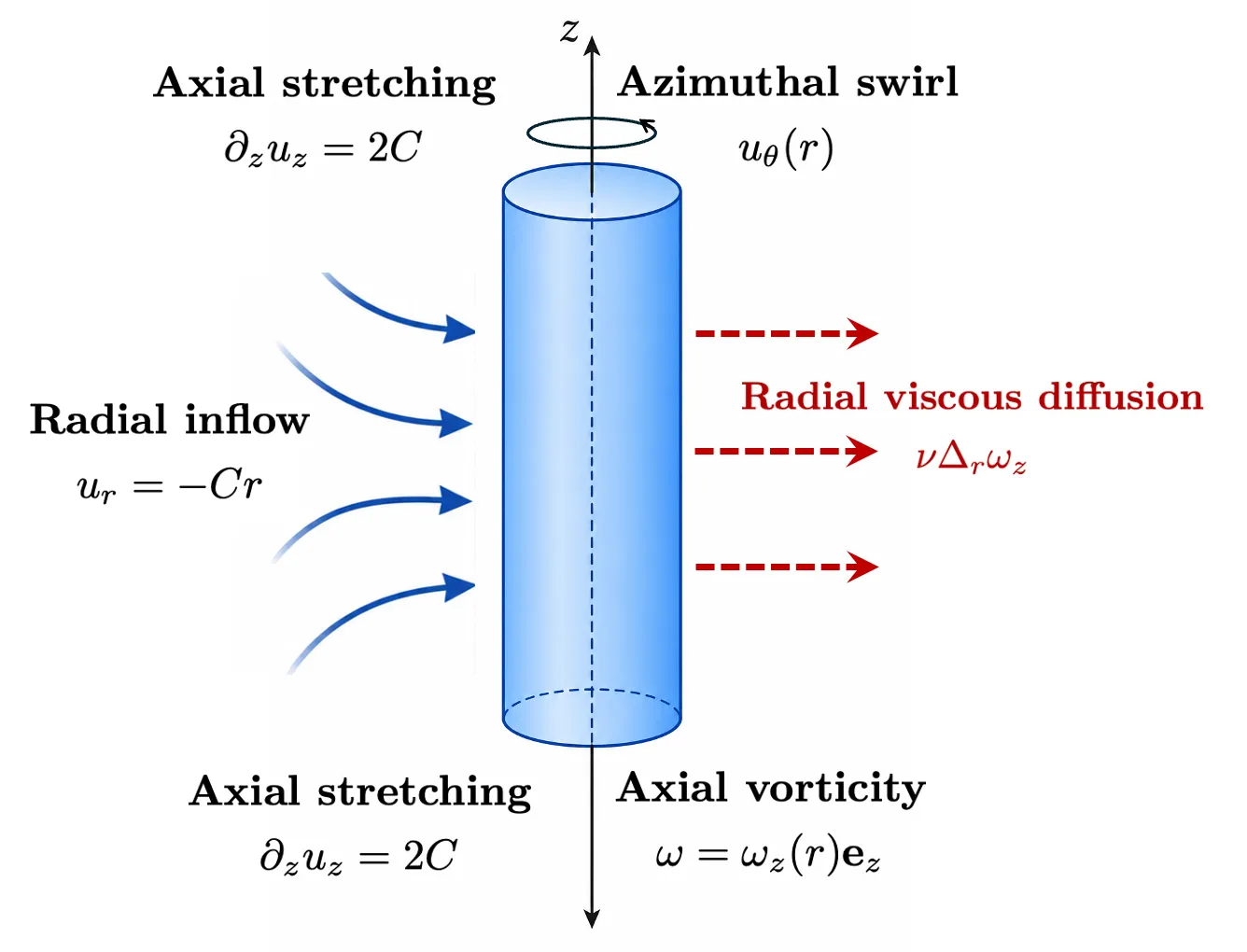}
\caption{\footnotesize 
\textbf{Classical Burgers vortex\,:} 
Radial inflow compresses and advects axial
vorticity toward the vortex axis, while
axial strain stretches the vorticity
and radial viscous diffusion opposes
its concentration. The resulting
steady vortex has characteristic
core radius $\delta\sim(\nu/C)^{1/2}$.
The imposed linear strain extends
to infinity, giving the complete
velocity field infinite kinetic energy
$\int_{\mathbb R^3}|\bu|^2\,d\bx=\infty$.
}\label{Fig1}
\end{figure*}

\section{The Burgers vortex as the starting point}
\label{sec:Burgers}

The Burgers vortex (Fig.~\ref{Fig1}) 
 is one of the simplest exact solutions of the
three-dimensional Navier--Stokes equations.  Although the recent singular
construction differs substantially from this vortex,
nevertheless these mechanisms provide a useful physical baseline for comparison, so we review the formulas. 
In cylindrical coordinates $(r,\theta,z)$, consider
the steady axisymmetric velocity field
\begin{equation}
u_r=-Cr,\qquad u_\theta=U(r),\qquad u_z=2Cz, \qquad C>0.
\label{eq:Burgers-velocity}
\end{equation}
The linear components
\begin{equation}
u_r^{(s)}=-Cr,\qquad u_z^{(s)}=2Cz
\label{eq:Burgers-strain}
\end{equation}
form an incompressible axisymmetric strain field,
since
\begin{equation}
\frac{1}{r}\partial_r(ru_r^{(s)}) +\partial_z u_z^{(s)}
=-2C+2C=0.
\end{equation}
Radial compression is therefore accompanied by
axial stretching. The azimuthal velocity is
\begin{equation}
U(r)=
\frac{\Gamma}{2\pi r}
\left[
1-\exp\left(-\frac{Cr^2}{2\nu}\right)
\right],
\label{eq:Burgers-swirl}
\end{equation}
where $\Gamma$ is the circulation at large radius.
Together with an appropriate pressure field,
Eqs.~\eqref{eq:Burgers-velocity}--\eqref{eq:Burgers-swirl}
constitute an exact stationary solution of the
full nonlinear Navier--Stokes equations, rather
than merely a kinematic incompressible model.

The pressure follows directly from the radial
and axial momentum equations. Because the
viscous terms associated with the linear strain
vanish, these give
\begin{equation}
\partial_r p=-C^2r+\frac{U^2(r)}{r},
\qquad
\partial_z p=-4C^2z.
\label{eq:Burgers-pressure-gradients}
\end{equation}
Consequently, up to an additive constant,
\begin{equation}
p(r,z)
=
-\frac12 C^2r^2
-2C^2z^2
+
\int_0^r\frac{U^2(s)}{s}\,ds .
\label{eq:Burgers-pressure}
\end{equation}
The quadratic terms represent the pressure
associated with the imposed strain, while
the integral supplies the radial pressure
correction required by the swirl. The 
vorticity is purely axial,
\begin{equation}
\bom=\omega_z(r)\be_z,
\qquad
\omega_z(r)
=
\frac{\Gamma C}{2\pi\nu}
\exp\left(-\frac{Cr^2}{2\nu}\right).
\label{eq:Burgers-omega}
\end{equation}
Nevertheless, the dynamics are genuinely
three-dimensional, since
\begin{equation}
(\bom\cdot\nabla)\bu
=
\omega_z\partial_z\bu
=
2C\omega_z\,\be_z
\label{eq:Burgers-stretching}
\end{equation}
is nonzero. This distinguishes the Burgers
vortex from two-dimensional Navier--Stokes
flow, in which vortex stretching is absent. 
Substitution into the steady axial vorticity
equation yields
\begin{equation}
-Cr\,\partial_r\omega_z
=
2C\omega_z
+
\nu\left(
\partial_r^2+\frac1r\partial_r
\right)\omega_z.
\label{eq:Burgers-full-balance}
\end{equation}
This equation displays the essential Burgers
mechanism: radial inflow advects vorticity
toward the axis, axial strain stretches and
amplifies it, and radial viscous diffusion
opposes its concentration. The Gaussian
profile \eqref{eq:Burgers-omega} represents
the exact steady balance among these effects. 
The characteristic core radius follows
from the stretching--diffusion balance,
\begin{equation}
C\omega_z\sim\nu\frac{\omega_z}{\delta^2},
\qquad
\delta\sim\left(\frac{\nu}{C}\right)^{1/2}.
\label{eq:Burgers-core}
\end{equation}
Thus the vortex has a fixed transverse
scale determined by the imposed strain
rate and viscosity.

The Burgers vortex is also dynamically
robust within the class for which its
stability has been studied.  \citet{Gallay2010} proved asymptotic stability
with respect to sufficiently small
three-dimensional perturbations for
arbitrary circulation Reynolds number. At large Reynolds
number, perturbations may nevertheless
undergo substantial transient amplification
before eventually decaying. The Burgers
vortex is therefore both an exact solution
and a stable realization of the
stretched-vortex mechanism.

Its principal limitation for the present
discussion is global. The imposed strain
field grows linearly with distance,
\[
u_r=-Cr,\qquad u_z=2Cz,
\]
and extends without decay to infinity.
Consequently, energy is infinite
\begin{equation}
\int_{\mathbb R^3}|\bu|^2\,d\bx=\infty.
\label{eq:Burgers-infinite-energy}
\end{equation}
The quadratic strain pressure,
\[
p^{(s)}
=
-\frac12C^2r^2-2C^2z^2,
\]
reflects the same globally imposed
straining geometry. Thus the Burgers
vortex provides an exact local model
of stretched-vortex dynamics, but
one embedded in an idealized
infinite-energy flow.

This distinction motivates the
developments that follow. The Burgers
vortex demonstrates that the
Navier--Stokes equations can sustain
an exact balance among radial
compression, vortex stretching,
and viscous diffusion. The subsequent
stretched-vortex constructions
explore what happens when the strain
becomes time dependent and dynamical,
additional vorticity components
develop, and finite-time concentration
becomes possible. The further challenge
of localizing such dynamics within
a globally finite-energy flow will
lead us to the recent \citet{OpenAI2026}
construction.

\section{Beyond Burgers\,: dynamically stretched vortices}\label{BeyondBurgers} 

\subsection{Lundgren's strained spiral vortex}\label{sec:Lundgren}

Lundgren's strained spiral-vortex model
extends the classical Burgers picture by 
allowing the imposed strain to vary in
time \citep{Lundgren1982}. This generalization 
makes explicit how the
history of axial stretching controls the transverse
scale of a vortex.

Consider the incompressible axisymmetric strain field
\begin{equation}
u_r^{(s)}=-\frac12 a(t)r,
\qquad
u_z^{(s)}=a(t)z.
\label{eq:Lundgren_strain}
\end{equation}
The radial compression and axial stretching satisfy
incompressibility identically:
\begin{equation}
\frac1r\partial_r(ru_r^{(s)})
+\partial_z u_z^{(s)}
=-a(t)+a(t)=0.
\end{equation}
A material particle moving with this imposed strain
satisfies
\begin{equation}
\frac{dr}{dt}=-\frac12a(t)r,
\label{eq:Lundgren_material_r}
\end{equation}
and therefore
\begin{equation}
r(t)=r(0)
\exp\left[-\frac12\int_0^t a(s)\,ds\right].
\label{eq:Lundgren_particle_r}
\end{equation}
Introduce Lundgren's stretching factor
\begin{equation}
S(t)=\exp\left[\int_0^t a(s)\,ds\right].
\label{eq:Lundgren_S}
\end{equation}
The radial motion becomes
\begin{equation}
r(t)=r(0)S(t)^{-1/2},
\label{eq:Lundgren_radial_contraction}
\end{equation}
so that a transverse vortex structure carried
by the strain contracts on the characteristic scale
\begin{equation}
\ell_r(t)\propto S(t)^{-1/2}.
\label{eq:Lundgren_radial_scale}
\end{equation}
The corresponding axial trajectory satisfies
\begin{equation}
\frac{dz}{dt}=a(t)z,
\qquad
z(t)=z(0)S(t).
\label{eq:Lundgren_axial_stretch}
\end{equation}
Thus a material element is stretched axially
by $S$ while each transverse dimension contracts
by $S^{-1/2}$. Its volume is preserved, since
\begin{equation}
S^{-1/2}S^{-1/2}S=1.
\end{equation}
Lundgren then introduces the stretched radial coordinate
\begin{equation}
R=S^{1/2}(t)r,
\label{eq:Lundgren_R}
\end{equation}
which remains constant along trajectories of the
imposed strain. This coordinate removes the radial
compression by continually magnifying the
contracting transverse scale.
The same stretching factor governs axial vorticity.
Lundgren writes
\begin{equation}
\omega_z(r,\theta,t)
=S(t)\Omega(R,\Theta,\tau),
\qquad \Theta=\theta,
\label{eq:Lundgren_vorticity_transform}
\end{equation}
with transformed time
\begin{equation}
\tau(t)=\int_0^t S(s)\,ds.
\label{eq:Lundgren_time}
\end{equation}
The factor $S(t)$ accounts for the direct amplification
of axial vorticity by stretching. 

In the transformed
variables $(R,\Theta,\tau)$, the remaining transverse
dynamics can be expressed as a two-dimensional
viscous vorticity problem. The transformation
therefore separates imposed three-dimensional
stretching from the internal vortex dynamics.
For constant strain $a(t)=a_0>0$,
\begin{equation}
S(t)=e^{a_0t},
\qquad
r(t)\sim e^{-a_0t/2},
\qquad
z(t)\sim e^{a_0t}.
\end{equation}
The transverse scale contracts exponentially
while the material element stretches axially.
Viscous diffusion opposes this contraction,
as in the steady Burgers balance.

Lundgren's model also allows non-axisymmetric
transverse vorticity. Differential rotation winds
the vorticity into spiral structures, while
stretching progressively reduces their transverse
scales. The resulting fine structure eventually
becomes susceptible to viscous diffusion. For our 
purposes, the most important consequence
is the relation between strain history and
transverse scale. Suppose
\begin{equation}
a(t)\sim\frac{\alpha}{T-t},
\qquad \alpha>0.
\end{equation}
Then
\begin{equation}
S(t)\sim(T-t)^{-\alpha},
\qquad
\ell_r(t)\sim(T-t)^{\alpha/2}.
\label{eq:Lundgren_inverse_time_scale}
\end{equation}
In particular, for $\alpha=1$,
\begin{equation}
\ell_r(t)\sim(T-t)^{1/2}.
\label{eq:Lundgren_half}
\end{equation}
This is a kinematic scaling consequence, not a
finite-time singularity result for Lundgren's
model. It establishes that an inverse-time strain
naturally produces the square-root transverse
scale encountered in later constructions.
Lundgren thus introduces two important ideas:
a prescribed time-dependent strain can produce 
vortex contraction, 
while differential rotation can wind initially non-axisymmetric transverse vorticity distributions into increasingly fine spiral structures.

 Later work by  \citet{BuntinePullin1989} extended
the strained-vortex framework to investigate
the interaction of pairs of Burgers vortices
embedded in a prescribed three-dimensional
strain field. Like-signed vortices were found
to generate increasingly fine spiral
structures before relaxing towards a single
axisymmetric vortex. In contrast, under
sufficiently strong transverse compression,
opposite-signed vortices developed adjacent
vortex layers, enhancing viscous cancellation
of their circulation. These calculations
illustrate how vortex interactions can
generate small spatial scales through
the intrinsic nonlinear dynamics.
Of particular relevance to the present
discussion is their investigation of
time-dependent singular strain, with axial
stretching and transverse compression rates
proportional to $(T-t)^{-1}$. Within their
restricted flow geometry, they identified
conditions under which viscous cancellation
could suppress an incipient inviscid
singularity. Thus, the development of singular
strain need not necessarily lead to singular
vorticity: the geometrical reorganization
of interacting vortices can provide a
competing mechanism.

\subsection{Dynamical strain and vorticity amplification}
\label{sec:dynamical_strain}

In Lundgren's model, the strain rate $a(t)$
is prescribed. A natural next step is to make
the strain itself a dynamical variable.
Following the stretched-vortex formulation
developed by 
\citet{GibbonFokasDoering1999}, 
and 
\citet{OhkitaniGibbon2000},
we allow the local axial stretching rate
to depend on position in the transverse plane.
We write the three-dimensional velocity as
\begin{equation}
\bU = (\bu,w),
\qquad
\bu=(u_1(x,y,t),u_2(x,y,t)),
\label{eq:GO_velocity_decomposition}
\end{equation}
with axial component
\begin{equation}
w(x,y,z,t)
=z\gamma(x,y,t)+\sigma(x,y,t).
\label{eq:GO_axial_velocity}
\end{equation}
Here $\gamma(x,y,t)$ is the local axial strain
rate, while $\sigma(x,y,t)$ is an additional
axial velocity independent of $z$. Since 
$\partial_z w=\gamma$, incompressibility
requires
\begin{equation}
\nabla\cdot\bm u=-\gamma,
\label{eq:GO_divergence}
\end{equation}
where $\nabla=(\partial_x,\partial_y)$.
Positive axial stretching is therefore
accompanied by horizontal convergence,
while axial compression corresponds to
horizontal divergence.

To preserve the assumed linear dependence
of $w$ on $z$, the pressure takes the form
\begin{equation}
P(x,y,z,t)
=p(x,y,t)+\frac12z^2 f(t),
\label{eq:GO_pressure}
\end{equation}
up to a possible term linear in $z$.
Here $f(t)$ is a spatially uniform pressure
coefficient, not an externally imposed
body force. Substitution into the three-dimensional
Navier--Stokes equations gives
\begin{equation}
\frac{D\bm u}{Dt}
=\nu\Delta\bm u-\nabla p,
\qquad
\nabla\cdot\bm u=-\gamma,
\label{eq:GO_horizontal_velocity}
\end{equation}
together with
\begin{equation}
\frac{D\gamma}{Dt}+\gamma^2
=\nu\Delta\gamma-f(t),
\label{eq:GO_gamma_preconstraint}
\end{equation}
and
\begin{equation}
\frac{D\sigma}{Dt}+\gamma\sigma
=\nu\Delta\sigma.
\label{eq:GO_sigma}
\end{equation}
Here
\begin{equation}
\frac{D}{Dt}
=\partial_t+\bm u\cdot\nabla
\label{eq:GO_material_derivative}
\end{equation}
is the material derivative in the transverse
plane. Unlike the imposed Lundgren strain,
$\gamma$ now evolves through transport,
viscosity, and nonlinear self-interaction.

To determine $f(t)$, consider a cross-sectional
domain $\mathcal A$ with impermeable boundary,
$\bm u\cdot\bm n=0$. Integrating
\eqref{eq:GO_divergence} gives
\begin{equation}
\int_{\mathcal A}\gamma\,dA=0.
\label{eq:GO_mean_zero}
\end{equation}
Thus axial stretching and compression must
balance in the cross-sectional mean. Assume 
also $\nabla\gamma\cdot\bm n=0$
on the boundary. Integration of
\eqref{eq:GO_gamma_preconstraint} then gives
\begin{equation}
f(t)
=-\frac{2}{|\mathcal A|}
\int_{\mathcal A}\gamma^2\,dA.
\end{equation}
The factor of two arises because
\begin{equation}
\int_{\mathcal A}
\bm u\cdot\nabla\gamma\,dA
=
-\int_{\mathcal A}\gamma\nabla\cdot\bm u\,dA
=
\int_{\mathcal A}\gamma^2\,dA.
\end{equation}
Consequently, the closed strain equation is
\begin{equation}
\frac{D\gamma}{Dt}+\gamma^2
=
\nu\Delta\gamma
+
\frac{2}{|\mathcal A|}
\int_{\mathcal A}\gamma^2\,dA.
\label{eq:GO_gamma}
\end{equation}
This equation exposes the essential dynamics:
local nonlinear strain evolution is coupled
to a spatially uniform, nonlocal constraint.
The latter depends on the mean-square strain
throughout the cross-section and follows
from incompressibility and the boundary
conditions. The connection to vorticity 
is direct. Let
\begin{equation}
\omega_3=\partial_xu_2-\partial_yu_1
\label{eq:GO_omega3_definition}
\end{equation}
denote the axial vorticity. Its evolution is
\begin{equation}
\frac{D\omega_3}{Dt}
=
\nu\Delta\omega_3+\gamma\omega_3.
\label{eq:GO_omega3}
\end{equation}
The term $\gamma\omega_3$ is the local
vortex-stretching contribution. Positive
$\gamma$ amplifies axial vorticity, while
negative $\gamma$ suppresses it.
Equations \eqref{eq:GO_gamma} and
\eqref{eq:GO_omega3} provide a direct
generalization of the Burgers mechanism:
the stretching coefficient is no longer
constant or prescribed, but is itself
a nonlinear dynamical field. Unlike the spatially uniform strain fields
of Burgers and Lundgren, the spatially
varying strain generates transverse
vorticity components through gradients
of the axial velocity. For $\sigma=0$,
these components change sign across the
central plane $z=0$, allowing a richer
vorticity geometry than that of the
classical stretched-vortex models.

The horizontal 
velocity can be reconstructed
from the strain and axial vorticity through
a Hodge--Helmholtz decomposition,
\begin{equation}
\bm u
=
-\nabla\Delta^{-1}\gamma
+
\nabla^\perp\Delta^{-1}\omega_3,
\label{eq:GO_Hodge}
\end{equation}
where
\begin{equation}
\nabla^\perp=(-\partial_y,\partial_x).
\end{equation}
The first term supplies the horizontal
divergence $-\gamma$, while the second
supplies the axial vorticity $\omega_3$.
The reconstruction is understood with
the appropriate boundary conditions
and harmonic component fixed. The 
reduced formulation therefore couples
two scalar dynamical fields, $\gamma$
and $\omega_3$, through the reconstructed
horizontal velocity. The conceptual
progression towards increasing dynamical complexity is now clear\,:
\begin{itemize}\itemsep 1mm
\item Burgers uses constant imposed strain,
producing a steady, axisymmetric vortex
with purely axial vorticity
(figure \ref{Fig2}(a))\,;
\item Lundgren allows prescribed time-dependent
strain, while differential rotation can
wind initially non-axisymmetric vorticity
distributions into fine spiral structures.
The vorticity nevertheless remains purely
axial (figure \ref{Fig2}(b))\,;
\item The dynamically stretched-vortex model
makes strain a spatially varying field governed
by the flow. Spatial gradients of the strain
introduce transverse vorticity components
that can take opposite signs, thereby
permitting a richer three-dimensional
vorticity geometry (figure \ref{Fig2}(c,d)).
\end{itemize}
\noindent 
The possibility that this nonlinear strain
may become singular in finite time is
the subject of the next subsection.

\subsection{Finite-time singular strain}
\label{sec:singular_strain}

The dynamically stretched-vortex framework
raises the question of whether the evolving
strain $\gamma(x,y,t)$ can become singular.
This possibility was investigated numerically
by 
\citet{OhkitaniGibbon2000},
analyzed rigorously by 
\citet{Constantin2000}, and illustrated
through exact cylindrically symmetric
solutions by 
\citet{GibbonMooreStuart2003}.

In the inviscid reduced system, the strain
satisfies
\begin{equation}
\frac{D\gamma}{Dt}
=
-\gamma^2+
\frac{2}{|\mathcal A|}
\int_{\mathcal A}\gamma^2\,dA,
\label{eq:OG_gamma_euler}
\end{equation}
subject to
\begin{equation}
\int_{\mathcal A}\gamma\,dA=0.
\label{eq:OG_gamma_mean_zero}
\end{equation}
The axial vorticity obeys
\begin{equation}
\frac{D\omega_3}{Dt}=\gamma\omega_3.
\label{eq:OG_omega_euler}
\end{equation}
The local term $-\gamma^2$ tends to
drive negative strain toward increasingly
negative values, while the positive
nonlocal term couples this tendency
to the mean-square strain. Whether
the nonlocal constraint can prevent
singularity is therefore a genuinely
dynamical question.

\citet{OhkitaniGibbon2000} studied this
competition numerically on a periodic
cross-sectional domain. For several
smooth initial conditions, they found
rapid strain growth consistent with
finite-time breakdown. For a sinusoidal
initial condition, pseudo-spectral and
high-order Taylor-series calculations
gave a singular time near $T\simeq1.4$,
with behavior consistent with
\begin{equation}
\|\gamma(t)\|_\infty
\sim\frac{1}{T-t}.
\label{eq:OG_inverse_time}
\end{equation}
Thus the inverse-time strain introduced
kinematically in the Lundgren framework
appears here as a possible consequence
of nonlinear evolution.

The associated vorticity geometry is
more complicated than that of a
stretched Burgers tube. In regions
where $\gamma<0$, axial compression
suppresses $\omega_3$, while transverse
vorticity components can become strongly
amplified. \citet{OhkitaniGibbon2000} described
this tendency as a ``two-dimensionalization''
of the vorticity vector, with intense
vorticity organizing into hollow or
ring-like cylindrical structures.

\citet{Constantin2000} subsequently 
obtained an exact Lagrangian representation 
of the inviscid nonlocal Riccati system. 
Along characteristics, the underlying local 
Riccati structure contains the factor
\begin{equation}
\frac{\gamma_0(a)}
{1+\tau\gamma_0(a)},
\label{eq:Constantin_Riccati_factor}
\end{equation}
where $a$ labels the initial particle
position and $\tau$ is a transformed time.
For smooth mean-zero initial strain
with a negative minimum,
\begin{equation}
m_0=\min_{\mathcal A}\gamma_0<0,
\end{equation}
the denominator can vanish in finite
transformed time. An important consequence 
of the nonlocal constraint is that the singularity is
two-sided. 
\citet{Constantin2000} proved, for suitable smooth mean-zero initial data,
that
\begin{equation}
\min_{\mathcal A}\gamma(\cdot,t)
\longrightarrow-\infty,
\qquad
\max_{\mathcal A}\gamma(\cdot,t)
\longrightarrow+\infty
\quad(t\uparrow T).
\label{eq:Constantin_two_sided}
\end{equation}
Strong axial compression and stretching
therefore develop simultaneously.
The positive-strain regions amplify
axial vorticity, while negative-strain
regions can support intensified
transverse vorticity. This is a
substantially richer geometry than
uniform stretching of a Burgers tube.

A complementary example is provided
by the exact Euler solutions of
\citet{GibbonMooreStuart2003}.
They considered cylindrically symmetric
velocity fields
\begin{equation}
\bm U(r,z,t)
=
\left(u(r,t),v(r,t),z\gamma(r,t)\right).
\label{eq:GMS_ansatz}
\end{equation}
One explicit solution has
\begin{equation}
\gamma(r,t)
=
-\frac{\exp(-\alpha r^2)}{T-t},
\label{eq:GMS_gamma}
\end{equation}
and
\begin{equation}
u(r,t)
=
\frac{1-\exp(-\alpha r^2)}
{2\alpha r(T-t)},
\qquad
v(r,t)=0.
\label{eq:GMS_radial_velocity}
\end{equation}
The strain diverges at the inverse-time
rate, while the vorticity is purely
azimuthal:
\begin{equation}
\bom=\omega_\theta\be_\theta,
\qquad
\omega_\theta=-z\,\partial_r\gamma.
\label{eq:GMS_vorticity}
\end{equation}
The resulting structure may be viewed
as a vortex ring extended into an
infinite hollow cylinder. 
The inverse-time behavior also appears
in the Lagrangian description. Along
a characteristic labeled by $\phi$,
\begin{equation}
\gamma
=
\frac{\gamma_0(\phi)}
{1+t\gamma_0(\phi)}.
\label{eq:GMS_characteristic}
\end{equation}
A sufficiently negative initial strain
causes the denominator to vanish in
finite time. For
\begin{equation}
\gamma_0(\phi)
=
-\frac{\exp(-\alpha\phi^2)}{T},
\end{equation}
the characteristic representation
recovers the explicit singular
strain profile.

These results connect naturally to
the Lundgren scaling of Sec.~\ref{sec:Lundgren}.
An inverse-time stretching rate with
the appropriate coefficient produces
a square-root transverse scale,
\begin{equation}
|\gamma|\sim(T-t)^{-1}
\quad\Longrightarrow\quad
\ell_r\sim(T-t)^{1/2},
\label{eq:singular_strain_radial_scale}
\end{equation}
at the level of the corresponding
stretched-vortex kinematics.

An essential qualification remains.
These singular constructions do not
provide finite-energy blow-up solutions
of the unrestricted three-dimensional
Euler or Navier--Stokes equations.
Their stretched-vortex ansatz imposes
an unbounded axial geometry, and
the associated velocity fields have
infinite kinetic energy. The
Gibbon--Moore--Stuart solutions
make this limitation explicit.

Nevertheless, the classical framework
demonstrates that dynamically generated
strain, inverse-time growth, and
multicomponent vorticity amplification
can coexist in exact or reduced fluid
models. The remaining challenge is
to localize such dynamics within a
globally admissible finite-energy flow.

\subsection{What has been achieved and what remains missing?}
\label{sec:what_remains}

\begin{figure*}[ht!]
\centering
\includegraphics[width=1.0\linewidth]{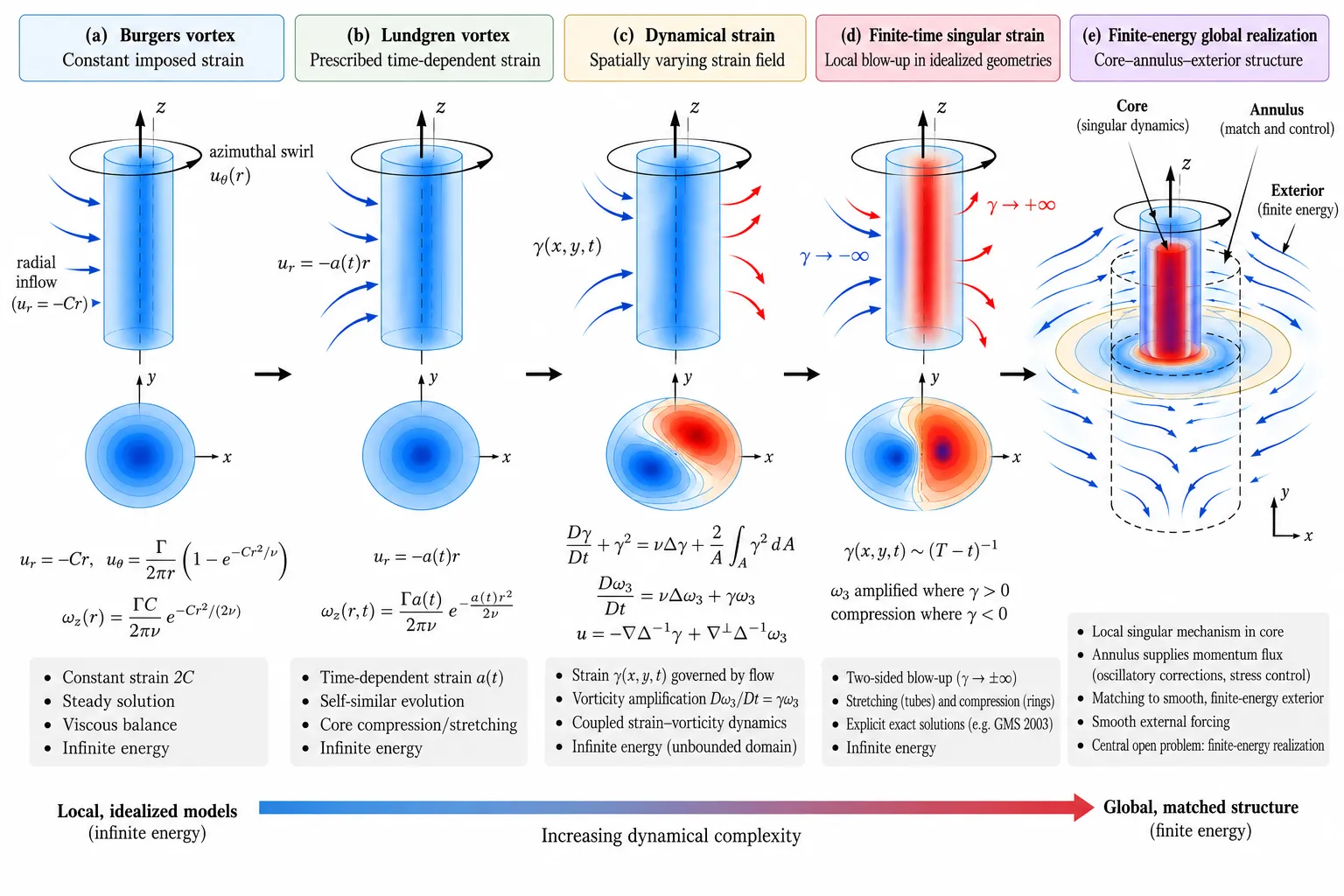}
\caption{\footnotesize 
\textbf{Progression from the classical Burgers vortex
toward finite-energy singular vortex constructions.}
(a) The Burgers vortex combines imposed axial strain,
radial compression, swirl, and viscous diffusion in
an exact steady configuration with infinite energy.
(b) Lundgren introduces time-dependent strain,
linking accumulated stretching to radial contraction
and spiral vorticity structure.
(c) Dynamically stretched-vortex models replace
prescribed strain by a spatially varying field
coupled to the vorticity.
(d) These models admit finite-time singular strain,
including simultaneous stretching and compression;
related exact solutions exhibit blow-up in
infinite-energy geometries.
(e) The \citet{OpenAI2026} construction addresses the additional
problem of embedding a singular concentrating core
within a globally finite-energy flow. An active
annular region supplies the nonlinear momentum
transport needed to reconcile the concentrating
background with a regular exterior and smooth
external forcing. 
The red and blue regions in panels (c) and (d)
schematically represent oppositely signed
transverse vorticity components, illustrating
the richer vorticity geometry made possible
by spatially varying strain. These regions
are illustrative and do not represent
computed vorticity fields.}
\label{Fig2}
\end{figure*}

The progression from Burgers through Lundgren
to dynamically singular strain is summarized
in Fig.~\ref{Fig2}. The essential developments
are the replacement of constant imposed strain
by time-dependent and eventually dynamical
strain, the appearance of richer vorticity
geometry, and the possibility of finite-time
singular behavior within idealized classes
of flows.
The appearance of inverse-time strain and
a shrinking transverse scale is particularly
relevant to the recent construction. As shown
in Sec.~\ref{sec:Lundgren}, a strain
$a(t)\sim\alpha/(T-t)$ produces
$\ell_r\sim(T-t)^{\alpha/2}$.
The exponent $1/2$ therefore has a
recognizable antecedent in classical
stretched-vortex kinematics.

A fundamental limitation of these
earlier constructions is their global
geometry. In the dynamically stretched class,
\begin{equation}
w(x,y,z,t)
=z\gamma(x,y,t)+\sigma(x,y,t),
\end{equation}
so the axial velocity generally grows
linearly with $z$. Consequently, the
kinetic energy
\begin{equation}
E(t)=\frac12
\int_{\mathbb R^3}
|\bm U(\bm x,t)|^2\,d\bm x
\label{eq:kinetic_energy}
\end{equation}
is infinite for the nontrivial
stretched configurations considered here.
The singular dynamics rely on an
indefinitely extended straining geometry
that cannot be retained in a
finite-energy construction.

This changes the nature of the problem.
It is not sufficient to identify
a local mechanism capable of amplifying
vorticity without bound. That mechanism
must also be localized and connected
dynamically to a regular exterior.
Three requirements must therefore
be satisfied simultaneously:
\begin{equation*}
\begin{array}{ll}
\text{(i)}&
\text{a local singular concentration mechanism,}\\[1mm]
\text{(ii)}&
\text{global finite-energy localization,}\\[1mm]
\text{(iii)}&
\text{a dynamically consistent transition
to the exterior.}
\end{array}
\label{eq:three_requirements}
\end{equation*}

Localization is not a passive operation.
Multiplying an infinite-energy stretched
vortex by a spatial cutoff generally
destroys the exact momentum balance
and may also violate incompressibility.
The resulting residuals must be controlled
without eliminating the singular
inner dynamics.

The distinction is not simply the
presence of viscosity.  \citet{OhkitaniGibbon2000}
 found numerically that small
viscosity weakened and delayed the
apparent singular growth within their
special infinite-energy class, without
eliminating it in the computations. 
 This is 
not a finite-energy
Navier--Stokes blow-up result.
It emphasizes instead the additional
difficulty of reconciling viscosity,
local concentration, and global
momentum balance.

The  \citet{OpenAI2026} construction may be
viewed as addressing this missing
global step. Its leading-order core
retains recognizable elements of
classical stretched-vortex dynamics,
but the singular background cannot
simply be truncated and joined to
a regular exterior. The construction
instead uses a concentrating core,
an active annular transition region,
and a regular pure-swirl exterior, as illustrated
schematically in Fig.~\ref{Fig2}(e).

The central advance is therefore
not merely the appearance of singular
strain or shrinking vortex scales,
but their realization within a
globally finite-energy flow with
smooth external forcing. We now
turn to the physical structure
of that concentrating flow.

\section{The OpenAI finite-energy Navier--Stokes construction\,:
physical picture}\label{sec:physical_picture}

We now turn from classical stretched-vortex theory to
the physical structure of the OpenAI Navier--Stokes
singularity construction. We first describe the
leading-order axisymmetric background and its
characteristic length, velocity, and vorticity
scales. We then introduce a new, exactly incompressible
Gaussian model that illustrates anisotropic
concentration, unbounded velocity with vanishing
kinetic energy, and the associated vorticity
hierarchy. Finally, we compare the dominant
vorticity balances with those of the Burgers vortex.
The Gaussian model is purely kinematic; the
dynamical profile equations and momentum residuals
of the actual construction are examined in 
\S\ref{sec:leading_core}.

\subsection{The concentrating axisymmetric background}
\label{sec:concentrating_background}

The starting point of the \citet{OpenAI2026} construction is a time-dependent,
axisymmetric background with swirl,
\begin{equation}
\bu^{(0)}(r,z,t)
=
u_r^{(0)}(r,z,t)\be_r
+u_\theta^{(0)}(r,z,t)\be_\theta
+u_z^{(0)}(r,z,t)\be_z.
\label{eq:core_background_velocity}
\end{equation}
The singular time is denoted by $T$, normalized
to $T=1$ in the construction. The leading-order
background is independent of $\theta$, although
the complete corrected solution is not
axisymmetric.

The central flow combines radial transport,
rapidly increasing swirl, and strong axial
motion. Near the central plane, fluid is
transported inward and expelled in opposite
axial directions, while radial outflow occurs
farther from that plane. This meridional
circulation is more complicated than the
uniform axial stretching of the Burgers vortex.
Its detailed structure is determined by the
similarity profiles, rather than by scaling
considerations alone.

For an axisymmetric flow, the specific
angular momentum is
\begin{equation}
L=ru_\theta.
\label{eq:core_angular_momentum}
\end{equation}
For an axisymmetric Navier--Stokes solution
with vanishing azimuthal forcing, its evolution
satisfies
\begin{equation}
\left(
\partial_t+u_r\partial_r+u_z\partial_z
\right)L
=
\nu\left(
\partial_r^2-\frac1r\partial_r+\partial_z^2
\right)L.
\label{eq:core_angular_momentum_equation}
\end{equation}
In the inviscid limit, $L$ is conserved
along meridional particle trajectories,
so radial inflow can amplify swirl through
$u_\theta=L/r$. In the concentrating
background, however, angular-momentum
transport and viscosity enter the
leading-order dynamics, and the background
itself need not satisfy the complete
momentum equations independently.

Pressure is also essential. The radial
momentum equation contains the centripetal
acceleration $-u_\theta^2/r$, whose leading
balance is supplied by the radial pressure
gradient. The axial pressure gradient,
meridional transport, and viscous terms
jointly constrain the axial flow.
Incompressibility requires
\begin{equation}
\frac1r\partial_r(ru_r^{(0)})
+\partial_z u_z^{(0)}=0.
\label{eq:core_incompressibility}
\end{equation}
Thus the radial velocity and pressure
cannot be prescribed independently of
the leading similarity profiles. These
relations are developed explicitly in 
\S\ref{sec:leading_core}. 
The principal geometric feature is that
the region of intense motion contracts
in both radial and axial directions,
but at different rates. 

\subsection{Anisotropic concentration: radial and axial length scales}
\label{sec:core_anisotropy}

Let $\tau=T-t$. Within a fixed interior portion of the concentrating core, 
the OpenAI construction introduces characteristic length scales which 
are distinguished by the inclusion of a small 
parameter $h$
\begin{equation}
\ell_r\sim\tau^{1/2},
\qquad
\ell_z\sim\tau^{1/2-h},
\qquad
0<h<10^{-2}.
\label{eq:core_length_scales}
\end{equation}
While both lengths vanish as $t\uparrow T$,
the radial contraction is faster. Consequently,
\begin{equation}
\varepsilon(\tau)
=
\frac{\ell_r}{\ell_z}
\sim\tau^h\longrightarrow0,
\qquad
\frac{\ell_z}{\ell_r}
\sim\tau^{-h}\longrightarrow\infty.
\label{eq:core_aspect_ratio}
\end{equation}
The concentrating region becomes
increasingly slender, although both
dimensions shrink to zero. Since $h$
is small, the aspect ratio changes
slowly until very close to the
singular time. OpenAI's 
construction makes use of 
$\varepsilon(\tau)$ as a small parameter.

The radial exponent $1/2$ recalls
the Lundgren stretching relation
of \S\ref{sec:Lundgren}, in which
an inverse-time axial strain with
the appropriate coefficient produces
a transverse length proportional to
$\tau^{1/2}$. This is a kinematic
connection rather than an identification
of the recent core with a Lundgren vortex.
The distinct axial exponent $1/2-h$
introduces an additional asymptotic
separation of spatial scales. The 
characteristic volume of the
concentrating region is
\begin{equation}
V_{\rm core}
\sim\ell_r^2\ell_z
\sim\tau^{3/2-h}\longrightarrow0.
\label{eq:core_volume}
\end{equation}
This is the volume occupied by intense
motion, not a material volume.
Incompressibility preserves the volume
of a material parcel but does not
prevent a region of large velocity
from shrinking. The unequal lengths also separate
the characteristic derivative scales:
\begin{equation}
\partial_r\sim\ell_r^{-1}
\sim\tau^{-1/2},
\qquad
\partial_z\sim\ell_z^{-1}
\sim\tau^{-1/2+h}.
\label{eq:core_derivative_scales}
\end{equation}
For comparable variations in normalized
radial and axial coordinates, the
corresponding viscous diffusion rates
satisfy
\begin{equation}
\frac{\nu/\ell_z^2}{\nu/\ell_r^2}
\sim
\left(\frac{\ell_r}{\ell_z}\right)^2
\sim\tau^{2h}\longrightarrow0.
\label{eq:core_diffusion_ratio}
\end{equation}
Thus axial diffusion is asymptotically
weaker than radial diffusion.
The comparison with nonlinear transport
requires the velocity scales, to which
we now turn.

\subsection{Velocity scales, angular momentum, and Reynolds numbers}
\label{sec:core_velocity_scales}

The characteristic velocity magnitudes
in the concentrating core satisfy
\begin{equation}
U_r\sim\tau^{-1/2},
\qquad
U_\theta,\ U_z\sim\tau^{-1/2-h}.
\label{eq:core_velocity_scales}
\end{equation}
These are characteristic orders,
not pointwise lower bounds. In particular,
regularity on the symmetry axis requires
$u_\theta=0$ at $r=0$. Although the radial 
velocity is
asymptotically weaker than the
azimuthal and axial velocities,
the characteristic meridional
transport rates are comparable:
\begin{equation}
\frac{U_r}{\ell_r}=O(\tau^{-1}),
\qquad
\frac{U_z}{\ell_z}=O(\tau^{-1}).
\label{eq:core_transport_rates}
\end{equation}
Both radial and axial transport
therefore participate at the
inverse-time concentration rate. 
The characteristic specific angular
momentum and rotation rate are
\begin{equation}
L_{\rm core}
\sim\ell_r U_\theta\sim\tau^{-h},
\qquad
\Omega_{\rm core}
\sim\frac{U_\theta}{\ell_r}
\sim\tau^{-1-h}.
\label{eq:core_angular_scales}
\end{equation}
Thus the characteristic angular
momentum grows, and the increasing
swirl cannot be interpreted simply
as passive conservation of a fixed
value of $L$ along trajectories.
The rotation rate also grows
relative to the radial transport
rate by a factor of order
$\tau^{-h}$.

Using $\ell_r$ as the transverse
length scale, define
\begin{equation}
\mathrm{Re}_r
=\frac{U_r\ell_r}{\nu},
\qquad
\mathrm{Re}_\theta
=\frac{U_\theta\ell_r}{\nu}.
\label{eq:core_reynolds_definitions}
\end{equation}
For fixed viscosity $\nu>0$,
\begin{equation}
\mathrm{Re}_r=O(\nu^{-1}),
\qquad
\mathrm{Re}_\theta
\sim\frac{\tau^{-h}}{\nu}
\longrightarrow\infty.
\label{eq:core_reynolds_scaling}
\end{equation}
Radial advection and radial
viscosity retain comparable
temporal scaling, whereas the
azimuthal Reynolds number
increases without bound.
This is not a vanishing-viscosity
limit; $\nu$ remains fixed. The 
energy estimate is especially
revealing. With characteristic
velocity
$U_{\rm core}\sim\tau^{-1/2-h}$
and volume given by
Eq.~\eqref{eq:core_volume},
\begin{equation}
E_{\rm core}
\sim U_{\rm core}^2V_{\rm core}
\sim\tau^{-1-2h}\tau^{3/2-h}
=\tau^{1/2-3h}
\longrightarrow0.
\label{eq:core_energy_scaling}
\end{equation}
Thus unbounded local velocity is
compatible with a vanishing
contribution to kinetic energy.
Note here the required upper bound on $h$ is $h<1/6$, considerably larger then the OpenAI upper bound used for their estimates.
This estimate concerns the
concentrating core, not the
complete solution, whose annular
and exterior contributions must
also remain controlled.

We now demonstrate these
kinematic properties in an
explicit incompressible model.

\subsection{An elementary incompressible model of anisotropic finite-energy concentration}
\label{sec:kinematic_concentration_model}

Consider an axisymmetric Gaussian
velocity field with swirl that
reproduces the characteristic
concentration and vorticity scales
derived above. The model is
exactly incompressible but purely
kinematic; its momentum residual
is not asserted to remain smooth
through the singular time. 
Normalize $T=1$, let $\tau=1-t$,
and introduce
\begin{equation}
R=\frac{r}{\tau^{1/2}},
\qquad
Z=\frac{z}{\tau^{1/2-h}},
\qquad
G(R,Z)=e^{-(R^2+Z^2)}.
\label{eq:kinematic_similarity}
\end{equation}
The Gaussian level sets
$G=e^{-c}$, $c>0$, satisfy
\begin{equation}
\frac{r^2}{\tau}
+\frac{z^2}{\tau^{1-2h}}
=c,
\qquad
\frac{\ell_z}{\ell_r}
=\tau^{-h}.
\label{eq:kinematic_ellipsoids}
\end{equation}
They are shrinking ellipsoids
that become increasingly
elongated relative to their
radial width. These are
envelope surfaces, not
material surfaces. Define 
the Stokes streamfunction
\begin{equation}
\psi(r,z,t)
=
\frac12\tau^{-1/2-h}r^2G(R,Z),
\label{eq:kinematic_streamfunction}
\end{equation}
with meridional velocity
\begin{equation}
u_r=-\frac1r\partial_z\psi,
\qquad
u_z=\frac1r\partial_r\psi,
\label{eq:kinematic_meridional}
\end{equation}
and prescribe the swirl as
$u_\theta=\tau^{-1/2-h}RG$.
Direct differentiation gives
\begin{equation}
\begin{aligned}
u_r&=\tau^{-1/2}RZ\,G,\\
u_\theta&=\tau^{-1/2-h}R\,G,\\
u_z&=\tau^{-1/2-h}(1-R^2)G.
\end{aligned}
\label{eq:kinematic_velocity}
\end{equation}
The field is smooth for every
$t<1$, regular on the axis,
and rapidly decaying at
spatial infinity. Moreover,
\begin{equation}
\begin{aligned}
\nabla\cdot\bu
&=\frac1r\partial_r(ru_r)
+\partial_z u_z\\
&=-\frac1r\partial_r\partial_z\psi
+\frac1r\partial_z\partial_r\psi=0.
\end{aligned}
\label{eq:kinematic_divergence}
\end{equation}
Thus incompressibility holds
exactly. At the origin,
\begin{equation}
u_z(0,0,t)
=\tau^{-1/2-h}\longrightarrow\infty.
\label{eq:kinematic_blowup}
\end{equation}
The kinetic energy can be
evaluated explicitly:
\begin{equation}
E(t)
=
\frac12\int_{\mathbb R^3}|\bu|^2\,dV
=
\pi\int_{-\infty}^{\infty}
\int_0^\infty
(u_r^2+u_\theta^2+u_z^2)
\,r\,dr\,dz.
\label{eq:kinematic_energy}
\end{equation}
Using
$r\,dr\,dz
=\tau^{3/2-h}R\,dR\,dZ$,
Gaussian integration yields
\begin{equation}
E(t)
=
\pi\sqrt{\frac\pi2}
\left[
\frac14\tau^{1/2-3h}
+
\frac1{32}\tau^{1/2-h}
\right].
\label{eq:kinematic_energy_exact}
\end{equation}
The first term arises from the
azimuthal and axial velocities,
while the second comes from
the weaker radial velocity.
Both exponents are positive
for $0<h<1/6$, so
\begin{equation}
\|\bu(t)\|_\infty\longrightarrow\infty,
\qquad
E(t)\longrightarrow0
\quad(t\uparrow1).
\label{eq:kinematic_main_result}
\end{equation}
The distinction is that the $L^\infty$-norm
measures the maximum local velocity magnitude,
independently of the volume occupied by the
intense motion, whereas the $L^2$ norm reflects
both its amplitude and spatial extent.
More generally, the Gaussian model illustrates
how anisotropic concentration affects the
hierarchy of $L^p$ norms. Combining the
characteristic velocity amplitude with the
shrinking volume of intense motion gives
\begin{equation}
\|\bu(t)\|_{L^p}
\sim \tau^{-1/2-h+(3/2-h)/p}.
\end{equation}
The critical exponent separating the vanishing
from diverging norms in this model is therefore
\begin{equation}
p_c=\frac{3-2h}{1+2h}.
\end{equation}
For $p<p_c$ the norm tends to zero, for
$p=p_c$ it approaches a finite nonzero limit,
and for $p>p_c$ it becomes unbounded.

The $L^3$ norm plays a distinguished role
in three-dimensional Navier--Stokes regularity
theory. Under the natural scaling of the
unforced equations,
\begin{equation}
\bu_\lambda(\bx,t)
=\lambda\bu(\lambda\bx,\lambda^2t),
\qquad
p_\lambda(\bx,t)
=\lambda^2p(\lambda\bx,\lambda^2t),
\end{equation}
the velocity norms transform according to
\begin{equation}
\|\bu_\lambda(t)\|_{L^p}
=\lambda^{1-3/p}
\|\bu(\lambda^2t)\|_{L^p}.
\end{equation}
Thus $p=3$ is the scale-invariant exponent.
A celebrated result in Navier--Stokes
regularity theory establishes that a
uniform-in-time bound on the $L^3$ velocity
norm precludes finite-time singularity
formation for the unforced equations
\citep{Bed2022,ESS2003}. 
\citet{S2012}
subsequently strengthened this result,
showing that at a finite singular time $T$,
\begin{equation}
\lim_{t\uparrow T}\|\mathbf u(t)\|_{L^3}
=\infty.
\end{equation}

For classical isotropic similarity scaling
($h=0$), the $L^3$ norm of our Gaussian model
remains bounded, whereas for any $h>0$
it diverges as
\begin{equation}
\|\bu(t)\|_{L^3}
\sim \tau^{-4h/3}.
\end{equation}
In the OpenAI construction, the anisotropic
scaling provides a small parameter
$\tau^{2h}$ associated with the separation
of radial and axial viscous diffusion,
which is exploited in the expansion of
the background flow. Our Gaussian model
reveals an additional consequence of this
scaling: even an arbitrarily small positive
$h$ changes the critical $L^3$ norm from
bounded to divergent. This provides a
connection between the chosen scaling and
classical Navier--Stokes regularity theory,
although it does not establish that this
consideration motivated the construction
or that anisotropy is dynamically necessary.

\begin{figure*}[htbp]
\centering
\includegraphics[width=1.0\linewidth]
{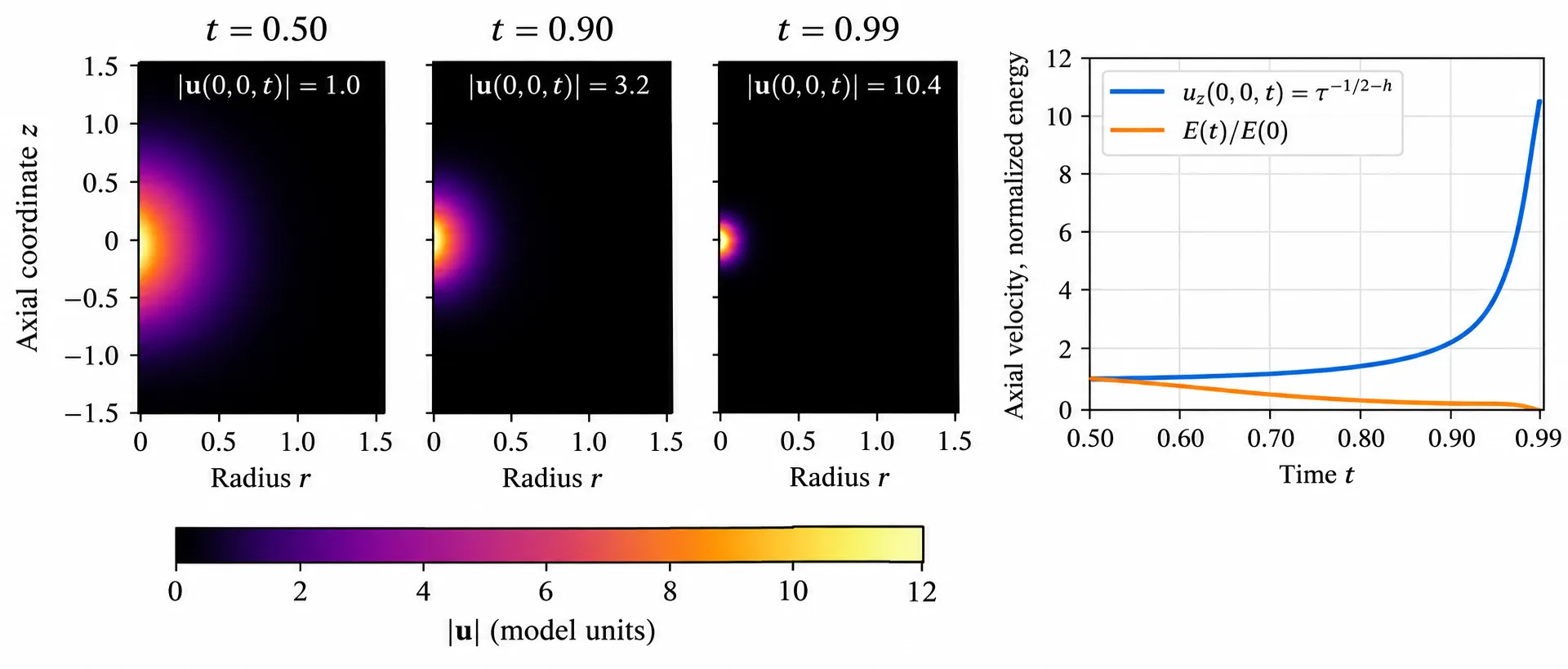}
\caption{\footnotesize 
\textbf{Anisotropic concentration with unbounded
velocity and vanishing energy in an incompressible model.}
The first three panels show $|\mathbf u|$
in the meridional $(r,z)$ plane at $t=0.50$,
$0.90$, and $0.99$, using the same color scale
and fixed nondimensional spatial coordinates.
The right panel compares the axial velocity
$u_z(0,0,t)=\tau^{-1/2-h}$ with the normalized
kinetic energy $E(t)/E(0)$.
The Gaussian envelope contracts on
$\ell_r\sim\tau^{1/2}$ and
$\ell_z\sim\tau^{1/2-h}$, with $h=0.008$.
The model is exactly incompressible but
does not solve the Navier--Stokes momentum
equations with smooth forcing.
}
\label{Fig3}
\end{figure*}

Figure~\ref{Fig3} illustrates this behavior.
The first three panels show the increasingly
concentrated velocity field at successive
times on a common spatial scale, while
the fourth compares the diverging axial
velocity with the decreasing normalized
kinetic energy. The model therefore
demonstrates how unbounded local velocity
can coexist with vanishing total kinetic
energy, while reproducing the leading
energy exponent of
Eq.~\eqref{eq:core_energy_scaling}
within an exactly incompressible flow.

The similarity variables also
make the effect of anisotropy
on derivatives explicit:
\begin{equation}
\partial_r=\tau^{-1/2}\partial_R,
\qquad
\partial_z=\tau^{-1/2+h}\partial_Z.
\label{eq:kinematic_derivative_scaling}
\end{equation}
For an axisymmetric scalar
$q(R,Z)$, the Laplacian becomes
\begin{equation}
\Delta q
=
\tau^{-1}
\left(
\partial_R^2+\frac1R\partial_R
\right)q
+
\tau^{-1+2h}\partial_Z^2q.
\label{eq:kinematic_scaled_laplacian}
\end{equation}
Axial diffusion is therefore
smaller than radial diffusion
by $\tau^{2h}$ for comparable
similarity-profile derivatives.
The cylindrical vector
Laplacian contains additional
radial curvature terms, but
these do not change the
radial--axial ordering.

The model also reproduces the
characteristic vorticity
hierarchy. Using the
axisymmetric identities of
Eq.~\eqref{eq:axisym-vorticity},
we obtain
\begin{equation}
\begin{aligned}
\omega_r
&=2\tau^{-1}RZ\,G,\\
\omega_\theta
&=2\tau^{-1-h}R(2-R^2)G
+\tau^{-1+h}R(1-2Z^2)G,\\
\omega_z
&=2\tau^{-1-h}(1-R^2)G.
\end{aligned}
\label{eq:kinematic_vorticity}
\end{equation}
Consequently,
\begin{equation}
|\omega_r|\sim\tau^{-1},
\qquad
|\omega_\theta|,\ |\omega_z|
\sim\tau^{-1-h},
\label{eq:kinematic_vorticity_scales}
\end{equation}
at the level of characteristic
magnitudes. The second term in
$\omega_\theta$ is smaller by
$\tau^{2h}$ wherever the
leading coefficient is nonzero.

\begin{figure*}[htbp]
\centering
\includegraphics[width=\linewidth]
{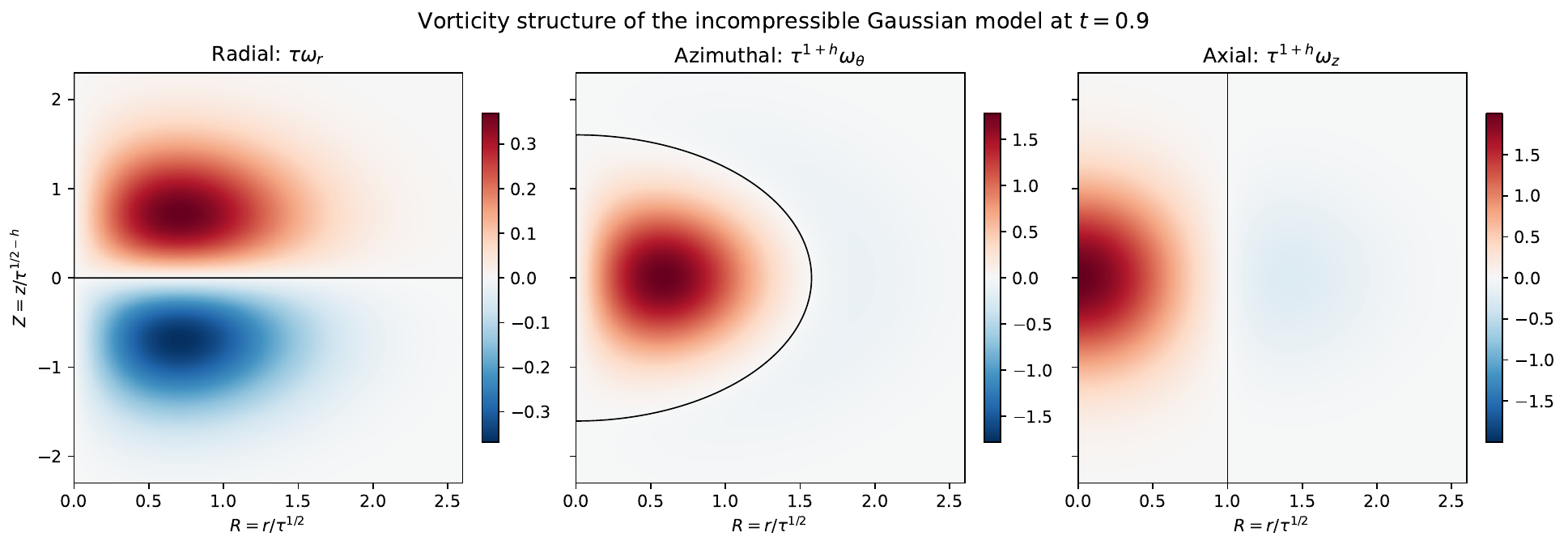}
\caption{\footnotesize 
\textbf{Vorticity of the exactly incompressible
Gaussian model.}
The radial, azimuthal, and axial
components are shown at $t=0.9$
in similarity coordinates
$R=r/\tau^{1/2}$ and
$Z=z/\tau^{1/2-h}$,
rescaled as $\tau\omega_r$,
$\tau^{1+h}\omega_\theta$,
and $\tau^{1+h}\omega_z$.
Red and blue denote opposite
signs, and black curves mark
zero crossings. The radial
component changes sign across
$z=0$, while the azimuthal
and axial components exhibit
distinct radial structures.
The plot uses $h=0.008$.
These are illustrative model
vorticity fields, not numerical
profiles of the OpenAI solution.
}
\label{Fig4}
\end{figure*}

Figure~\ref{Fig4} shows the
three vorticity components in
similarity coordinates. The
radial component changes sign
across the central plane,
while the azimuthal component
has a ring-like distribution
and the axial component
exhibits a central region
surrounded by vorticity of
opposite sign. These structures
arise directly from the
prescribed velocity field,
rather than from the dynamical
profile equations of the
recent construction.

The Gaussian model therefore
combines anisotropic concentration,
exact incompressibility, unbounded
velocity and vorticity, and
vanishing kinetic energy within
one elementary field. Its
limitations are dynamical:
the profiles are prescribed,
not selected by the coupled
similarity equations, and
the momentum residual is not
shown to remain smooth at
$t=1$. The model isolates
the kinematics that a genuine
singular construction must
reconcile with the full
Navier--Stokes equations.

\subsection{Vorticity structure of the concentrating core}
\label{sec:OpenAI_vorticity_structure}

We now return to the actual
leading-order axisymmetric
background. The characteristic
velocity and length scales
of Eqs.~\eqref{eq:core_velocity_scales}
and \eqref{eq:core_length_scales}
give
\begin{equation}
|\omega_r|\sim\tau^{-1},
\qquad
|\omega_\theta|,\ |\omega_z|
\sim\tau^{-1-h}.
\label{eq:OpenAI_vorticity_hierarchy}
\end{equation}
These are characteristic orders,
not pointwise lower bounds;
individual profile derivatives
may vanish or cancel.
Section~6.4 derives the
corresponding expressions
from the similarity profiles
of the recent construction.

The hierarchy follows directly
from the cylindrical vorticity
identities. Radial vorticity
measures axial variation of
swirl and therefore samples
the longer axial length
$\ell_z$. Axial vorticity
measures radial variation
of swirl, while azimuthal
vorticity is dominated by
radial shear of the axial
velocity. In particular,
\begin{equation}
\partial_z u_r
=O(\tau^{-1+h}),
\qquad
\partial_r u_z
=O(\tau^{-1-h}),
\label{eq:OpenAI_azimuthal_shear}
\end{equation}
so the first contribution
to $\omega_\theta$ is
smaller by $\tau^{2h}$
at the characteristic level.

This vorticity geometry
differs from that of the
classical Burgers vortex,
whose vorticity is purely
axial. The concentrating
core has substantial
azimuthal as well as
axial vorticity, recalling
aspects of the Ohkitani--Gibbon
and Gibbon--Moore--Stuart
flows discussed in
\S\ref{sec:singular_strain}.
The similarity concerns
multicomponent vorticity
and singular strain, not
identical profiles or
global energy properties.

The hierarchy
\eqref{eq:OpenAI_vorticity_hierarchy}
describes the leading-order
axisymmetric core rather
than the complete corrected
velocity field. The
non-axisymmetric annular
corrections introduced
later also contribute
vorticity and are needed
for the global momentum
balance.

\subsection{Dominant vorticity balances and the Burgers comparison}
\label{sec:core_vorticity_balances}

The vorticity equation
\eqref{eq:vorticity}
describes the competition
among local evolution,
transport, stretching,
tilting, viscosity, and
the curl of the external
force. For the classical
Burgers vortex, the steady
axial vorticity satisfies
\begin{equation}
-Cr\,\partial_r\omega_z
=
2C\omega_z
+
\nu\left(
\partial_r^2+\frac1r\partial_r
\right)\omega_z.
\label{eq:core_burgers_vorticity_balance}
\end{equation}
Radial advection, axial
stretching, and radial
diffusion form an exact
steady balance, with
fixed core width
$\delta\sim(\nu/C)^{1/2}$.

In the \citet{OpenAI2026}  concentrating
background, the characteristic
time scale is $\tau$,
and both meridional transport
rates are $O(\tau^{-1})$.
For either dominant vorticity
component $\omega_i$,
$i=\theta,z$, the principal
terms have characteristic order
\begin{equation}
\partial_t\omega_i,\quad
u_r\partial_r\omega_i,\quad
u_z\partial_z\omega_i,\quad
\nu\Delta_r\omega_i
=
O(\tau^{-2-h}),
\label{eq:core_vorticity_evolution_orders}
\end{equation}
where $\Delta_r$ denotes
the radial part of the
appropriate cylindrical
viscous operator. Axial
viscous diffusion is
smaller by $\tau^{2h}$.

The axial vorticity
equation makes the
stretching and tilting
contributions explicit:
\begin{equation}
\begin{aligned}
\partial_t\omega_z
+u_r\partial_r\omega_z
+u_z\partial_z\omega_z
={}&
\omega_r\partial_r u_z
+\omega_z\partial_z u_z\\
&+\nu\left(
\partial_r^2+\frac1r\partial_r
+\partial_z^2
\right)\omega_z
+(\nabla\times\bff)_z.
\end{aligned}
\label{eq:core_axial_vorticity_equation}
\end{equation}
The two stretching and
tilting terms satisfy
\begin{equation}
\omega_r\partial_r u_z
=O(\tau^{-2-h}),
\qquad
\omega_z\partial_z u_z
=O(\tau^{-2-h}).
\label{eq:core_stretching_orders}
\end{equation}
Both can therefore enter
at the same order as local
evolution, meridional
transport, and radial
viscosity.

These estimates establish
consistency of the
characteristic leading-order
balances; they do not
constitute an independent
solution of the unforced
vorticity equations.
The selected similarity
profiles and their momentum
residuals are examined
in \S\ref{sec:leading_core}, while the
annular corrections are
required for the complete
smoothly forced solution.

The contrast with Burgers
is now clear. Burgers has
a steady infinite-energy
background strain, fixed
radial width, and purely
axial vorticity. The
\citet{OpenAI2026} concentrating core
has time-dependent
anisotropic contraction,
multiple singular vorticity
components, and radial
viscosity retained at
leading order. Its
global finite-energy
realization additionally
requires an active annulus
and a regular exterior.

The core generates the
singular dynamics, while
the annulus supplies the
nonlinear momentum transport
needed for global completion.
With this physical picture
established, we turn in
\S\ref{sec:leading_core} to the similarity
profiles governing the
leading-order flow.
\begin{figure*}[ht!]
\centering
\includegraphics[width=1.0\linewidth]
{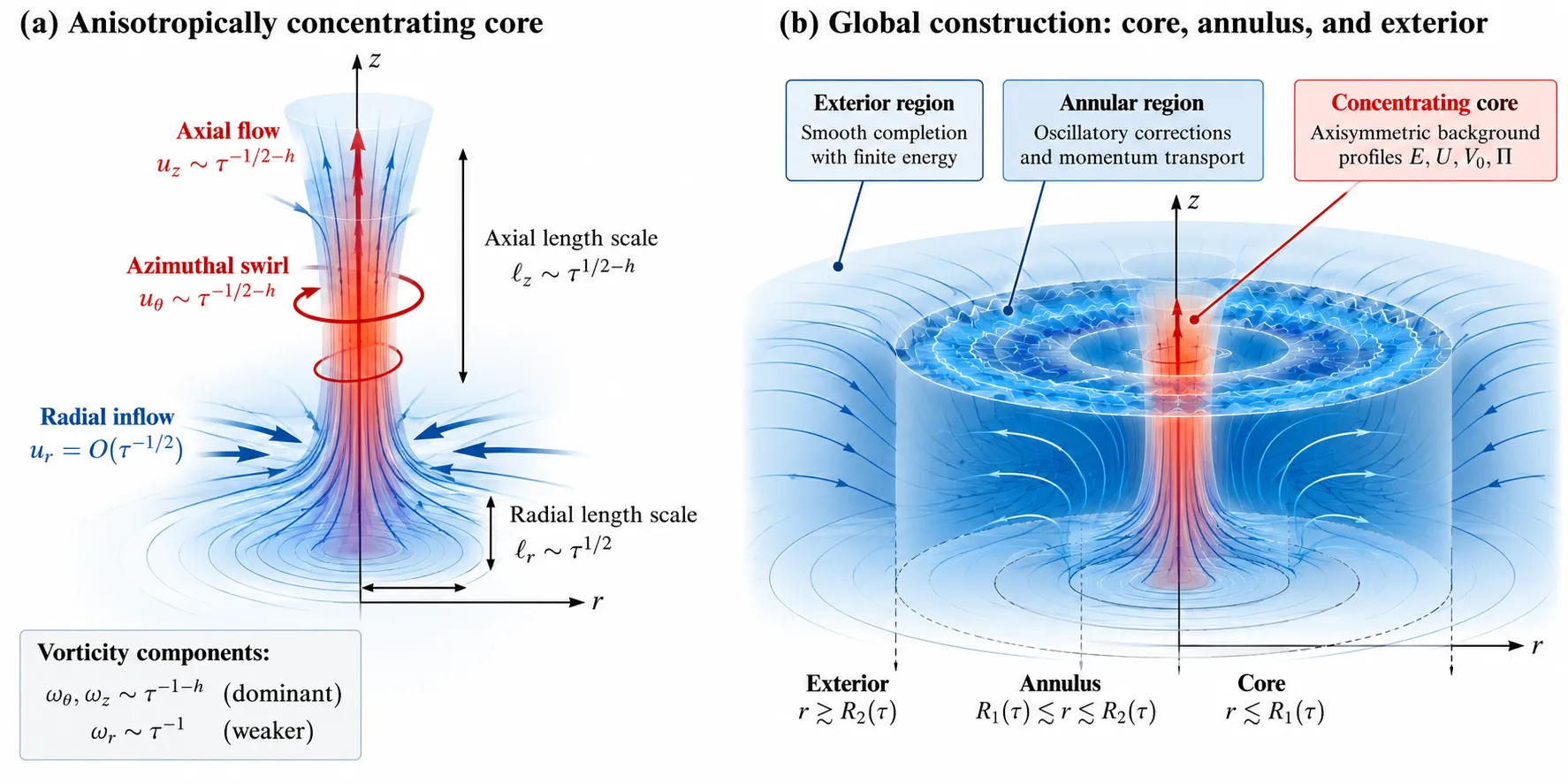}
\caption{\footnotesize 
\textbf{Anisotropic concentration and global
structure of the Navier--Stokes singularity
construction.}
\textbf{(a)} The axisymmetric concentrating
core, with radial inflow, strong swirl,
and axial transport on shrinking
spatial scales. The characteristic
lengths satisfy
$\ell_r\sim\tau^{1/2}$ and
$\ell_z\sim\tau^{1/2-h}$.
The azimuthal and axial velocities
grow as $\tau^{-1/2-h}$,
while radial velocity is
$O(\tau^{-1/2})$.
The dominant azimuthal and
axial vorticity components grow
as $\tau^{-1-h}$, compared with
$\tau^{-1}$ for radial vorticity.
\textbf{(b)} Schematic global
core--annulus--exterior architecture.
The core contains the singular
dynamics, the annulus supplies
nonlinear momentum transport
through oscillatory corrections,
and the exterior completes the
finite-energy flow. The streamlines
and arrows are schematic and
do not represent exact velocity
directions or streamline geometry
of the constructed solution.
}
\label{Fig5}
\end{figure*}

\section{Construction of the OpenAI leading-order core}
\label{sec:leading_core}

Having established the physical scales and vorticity
structure of the concentrating flow, we now examine
the construction of its leading-order axisymmetric
velocity and pressure fields. Our purpose is to make
the similarity formulation and its dynamical
constraints accessible without reproducing the full
technical proof of the OpenAI construction. We focus on
the similarity coordinates, the determination of
radial velocity from incompressibility, and the
coupled momentum residuals that govern the
admissible profiles.

\subsection{The similarity coordinates of Lei and Ren 
and the leading-order ansatz}\label{sec:similarity_ansatz}

The concentrating flow is described by a similarity
transformation that accommodates unequal radial
and axial contraction rates. Let $\tau=T-t$,
with $T=1$, and introduce
\begin{equation}
A=\frac12+h,\qquad
D=\frac12-h,\qquad
A+D=1,
\label{eq:core_AD}
\end{equation}
where $0<h<1/100$.
The similarity formulation and leading-order
profile construction have been developed in detail
by 
\citet{LeiRen2026a,LeiRen2026b}. It 
provides a concrete mathematical description of the 
concentrating axisymmetric background.
Rather than using independent coordinates
$r/\tau^{1/2}$ and $z/\tau^D$, their construction
introduces a positive concentration parameter
$q=q(z,\tau)$ and an axial similarity variable
$\eta$ through
\begin{equation}
\tau=q(1-\eta^2),\qquad
z=q^D\eta,\qquad
X=\frac{r^2}{2q},
\label{eq:core_similarity_coordinates}
\end{equation}
where $q>0$, $X\geq0$, and $|\eta|<1$. Eliminating 
$\eta$ gives
\begin{equation}
q-z^2q^{2h}=\tau.
\label{eq:core_q_implicit}
\end{equation}
For each $\tau>0$ and $z$, this equation
determines a unique positive $q$.
The concentration parameter therefore
depends on axial position as well as time. 
The transformation in \eqref{eq:core_similarity_coordinates} 
satisfies
\begin{equation}
q\sim\tau+|z|^{1/D}.
\label{eq:core_q_comparison}
\end{equation}
Within a fixed interior range
$|\eta|\leq\eta_c<1$, one has $q\sim\tau$.
Since
\begin{equation}
r=\sqrt{2qX},\qquad z=q^D\eta,
\label{eq:core_physical_coordinates}
\end{equation}
the characteristic dimensions for
$X,\eta=O(1)$ are
\begin{equation}
\ell_r\sim\tau^{1/2},\qquad
\ell_z\sim\tau^D=\tau^{1/2-h}\,,
\label{eq:core_recovered_scales}
\end{equation}
which recover the anisotropic scales
of Eq.~\eqref{eq:core_length_scales}. 
The leading-order axisymmetric velocity is
\begin{equation}
\bu^{(0)}
=
u_r^{(0)}\be_r+
u_\theta^{(0)}\be_\theta+
u_z^{(0)}\be_z.
\label{eq:core_velocity_decomposition}
\end{equation}
Its azimuthal and axial components are
represented by similarity profiles
$E(X,\eta)$ and $U(X,\eta)$
\begin{equation}
u_\theta^{(0)}=q^{-A}E(X,\eta),
\qquad
u_z^{(0)}=q^{-A}U(X,\eta).
\label{eq:core_tangential_ansatz}
\end{equation}
Since $q\sim\tau$ in the core, these
components have characteristic magnitude
$\tau^{-1/2-h}$, as found in \S\ref{sec:physical_picture}. 
The radial
velocity is represented through
the radial flux profile $V_0$:
\begin{equation}
ru_r^{(0)}=V_0(X,\eta),
\label{eq:core_radial_ansatz}
\end{equation}
or
\begin{equation}
u_r^{(0)}
=
\frac{V_0(X,\eta)}{\sqrt{2qX}}.
\label{eq:core_radial_velocity}
\end{equation}
For bounded regular profiles away from
the axis, this gives the weaker
characteristic scale $q^{-1/2}$. 
This representation is natural because
axisymmetric incompressibility requires
\begin{equation}
\frac1r\partial_r(ru_r^{(0)})
+\partial_z u_z^{(0)}=0.
\label{eq:core_incompressibility-extra}
\end{equation}
Thus $V_0$ is determined by the axial
profile rather than prescribed
independently. The leading pressure 
is written as
\begin{equation}
p^{(0)}=q^{-2A}\Pi(X,\eta)
=q^{-1-2h}\Pi(X,\eta)
\label{eq:core_pressure_ansatz}
\end{equation}
whose scaling is quadratic in the
dominant velocity amplitude.
The leading radial momentum balance is
\begin{equation}
\partial_r p^{(0)}
=
\frac{(u_\theta^{(0)})^2}{r},
\label{eq:core_centrifugal_balance}
\end{equation}
which, with pressure normalized at
radial infinity, gives
\begin{equation}
\Pi(X,\eta)
=
-\int_X^\infty
\frac{E(x,\eta)^2}{2x}\,dx.
\label{eq:core_pressure_profile}
\end{equation}
Thus the leading pressure profile is
determined by the swirl. Regularity 
at the symmetry axis requires
the profile combinations
\begin{equation}
\frac{E(X,\eta)}{\sqrt{2X}},
\qquad
U(X,\eta),
\qquad
\frac{V_0(X,\eta)}{X}
\label{eq:core_axis_regular_profiles}
\end{equation}
to extend smoothly to $X=0$.
These conditions ensure the appropriate
axis behavior of the velocity components. 
The concentrating core corresponds to
a fixed similarity domain
\begin{equation}
0\leq X\leq X_c,\qquad
|\eta|\leq\eta_c<1,
\label{eq:core_similarity_domain}
\end{equation}
with fixed positive $X_c$ and $\eta_c$.
Although this domain is fixed in
similarity coordinates, its physical
dimensions shrink as $t\uparrow T$. 
The profiles $E$, $U$, $V_0$, and $\Pi$
are therefore coupled. Incompressibility
determines $V_0$ from $U$, the leading
radial momentum balance determines
$\Pi$ from $E$, and the remaining
tangential equations constrain
the admissible swirl and axial profiles.

\subsection{Incompressibility and the determination of radial velocity}
\label{sec:core_incompressibility_profile}

We now derive the relation between
the axial profile $U$ and radial
flux $V_0$. From
Eq.~\eqref{eq:core_similarity_coordinates},
$q$ and $\eta$ are independent of $r$,
so
\begin{equation}
\frac1r\partial_r
=\frac1q\partial_X\,.
\label{eq:core_radial_derivative}
\end{equation}
The axial derivative is less immediate
because $q$ and $\eta$ both depend
on $z$. Differentiating both 
$\tau=q(1-\eta^2)$ and $z=q^D\eta$ 
with respect to $z$ at fixed $\tau$ 
allows us to solve for $q_{z}$ and $\eta_{z}$ 
\begin{equation}
q_z=\frac{2\eta q^A}{K(\eta)},
\qquad
\eta_z=\frac{(1-\eta^2)q^{-D}}{K(\eta)},
\label{eq:core_q_eta_derivatives}
\end{equation}
where
\begin{equation}
K(\eta)=1-2h\eta^2.
\label{eq:core_K_definition}
\end{equation}
Since $0<h<1/100$ and $|\eta|<1$,
$K(\eta)$ is strictly positive.
Differentiating $X=r^2/(2q)$ gives
\begin{equation}
X_z
=
-\frac{X}{q}q_z
=
-\frac{2\eta Xq^{-D}}{K(\eta)}.
\label{eq:core_X_z_derivative}
\end{equation}
Applying the chain rule to
$u_z^{(0)}=q^{-A}U(X,\eta)$ gives
\begin{equation}
\partial_z u_z^{(0)}
=-Aq^{-A-1}q_zU +q^{-A}
\left(U_XX_z+U_\eta\eta_z\right),
\label{eq:core_axial_chain_rule}
\end{equation}
and then $A+D=1$ produces
\begin{equation}
\partial_z u_z^{(0)}
=
\frac{q^{-1}}{K(\eta)}
\left[
(1-\eta^2)U_\eta
-2\eta XU_X
-2A\eta U
\right].
\label{eq:core_axial_velocity_derivative}
\end{equation}
Substituting into incompressibility,
Eq.~\eqref{eq:core_incompressibility-extra},
we obtain
\begin{equation}
\partial_XV_0
=
-\frac1{K(\eta)}
\left[
(1-\eta^2)U_\eta
-2\eta XU_X
-2A\eta U
\right].
\label{eq:core_V0_equation}
\end{equation}
Axis regularity requires
\begin{equation}
V_0(0,\eta)=0.
\label{eq:core_V0_axis_condition}
\end{equation}
Integrating from the axis therefore gives
\begin{equation}
V_0(X,\eta)
=
-\frac1{K(\eta)}
\int_0^X
\Big[
(1-\eta^2)U_\eta(x,\eta)
-2\eta xU_x(x,\eta)
-2A\eta U(x,\eta)
\Big]\,dx\,.
\label{eq:core_V0_integral}
\end{equation}
The radial velocity follows from
\begin{equation}
u_r^{(0)}
=
\frac{V_0(X,\eta)}{\sqrt{2qX}}.
\label{eq:core_radial_velocity_determined}
\end{equation}
This integral representation establishes
that the radial velocity is determined
uniquely by the axial profile, subject
to regularity at the axis. If $U$ and 
its derivatives are smooth at $X=0$, then
\begin{equation}
V_0(X,\eta)=O(X)
\qquad(X\to0),
\end{equation}
and consequently
\begin{equation}
u_r^{(0)}=O(r)
\qquad(r\to0)
\end{equation}
for fixed $t<T$, as required for a
smooth axisymmetric velocity field. 
For $X=O(1)$ and bounded similarity
profiles, the radial velocity has
characteristic magnitude $q^{-1/2}$.
Although weaker than the axial
velocity, it acts over the smaller
radial length scale and therefore
has transport rate
\begin{equation}
\frac{|u_r^{(0)}|}{\ell_r}
=O(q^{-1}).
\end{equation}
Finally, incompressibility alone
does not determine the direction
of radial transport. The sign
of $V_0$ depends on the selected
axial profile through
Eq.~\eqref{eq:core_V0_integral}.
The detailed meridional circulation
must therefore emerge from the
dynamical profile equations.

\subsection{Coupled swirl, axial-flow, and pressure profile equations}
\label{sec:core_coupled_profiles}

The leading field is now reduced
to two principal profiles:
the swirl $E(X,\eta)$ and axial
velocity $U(X,\eta)$. The radial
flux $V_0$ follows from
Eq.~\eqref{eq:core_V0_integral},
and the pressure profile $\Pi$
from Eq.~\eqref{eq:core_pressure_profile}.

The construction does not require
this leading field to solve the
complete Navier--Stokes equations
independently. Instead, its
tangential momentum residuals
must admit stress corrections
supported in the annular region
\citep{OpenAI2026}.

\paragraph{Differentiation in similarity variables.}

Introduce
\begin{equation}
d(\eta)=1-\eta^2,
\qquad
K(\eta)=1-2h\eta^2,
\label{eq:core63_dK}
\end{equation}
and define, for a profile
$F(X,\eta)$,
\begin{equation}
\begin{aligned}
\mathcal T_bF
&=
\frac{-bF+XF_X+D\eta F_\eta}{K(\eta)},\\
\mathcal Z_bF
&=
\frac{
2b\eta F-2\eta XF_X+d(\eta)F_\eta
}{K(\eta)}.
\end{aligned}
\label{eq:core63_operators}
\end{equation}
Direct differentiation gives
\begin{equation}
\begin{aligned}
\partial_t(q^bF)
&=q^{b-1}\mathcal T_bF,\\
\partial_z(q^bF)
&=q^{b-D}\mathcal Z_bF,\\
\frac1r\partial_rF
&=\frac1qF_X.
\end{aligned}
\label{eq:core63_derivatives}
\end{equation}
For example, at fixed $(r,z)$,
\begin{equation}
q_t=-\frac1K,\qquad
X_t=\frac{X}{qK},\qquad
\eta_t=\frac{D\eta}{qK}.
\end{equation}
These operators incorporate the
position dependence of $q$ and
simplify the momentum equations.

\paragraph{Swirl and angular momentum.}

We use the specific angular momentum
$L=ru_\theta$, introduced in
\S\ref{sec:concentrating_background}.
Define
\begin{equation}
H(X,\eta)=\sqrt{2X}\,E(X,\eta),
\qquad
L^{(0)}=q^{-h}H(X,\eta).
\label{eq:core63_H}
\end{equation}
The second identity follows from
Eq.~\eqref{eq:core_tangential_ansatz}
and $1/2-A=-h$. The radial advection term is
\begin{equation}
u_r^{(0)}\partial_rL^{(0)}
=q^{-h-1}V_0H_X.
\label{eq:core63_radial_adv_H}
\end{equation}
The time derivative and axial
transport have the same prefactor,
$q^{-h-1}$, while radial diffusion
satisfies
\begin{equation}
\left(
\partial_r^2-\frac1r\partial_r
\right)L^{(0)}
=
2q^{-h-1}XH_{XX}.
\label{eq:core63_H_diffusion}
\end{equation}
Retaining radial viscosity and
setting aside the asymptotically
smaller axial diffusion, the
angular-momentum residual is
\begin{equation}
\mathcal F_H
=
\mathcal T_{-h}H
+V_0H_X
+U\mathcal Z_{-h}H
-2\nu XH_{XX}.
\label{eq:core63_FH}
\end{equation}
The corresponding physical
angular-momentum residual is
$q^{-h-1}\mathcal F_H$.
Its vanishing would yield a
closed leading-order swirl
equation, but the construction
allows a controlled residual
where annular stresses act.

\paragraph{Axial momentum and pressure coupling.}

For the axial velocity, the
leading pressure profile satisfies
\begin{equation}
\Pi_X=\frac{E^2}{2X},
\qquad
\Pi(X,\eta)
=
-\int_X^\infty
\frac{E(x,\eta)^2}{2x}\,dx.
\label{eq:core63_pressure_recall}
\end{equation}
Radial advection has the form
$q^{-A-1}V_0U_X$, and radial
diffusion gives
\begin{equation}
\left(
\partial_r^2+\frac1r\partial_r
\right)u_z^{(0)}
=
2q^{-A-1}(U_X+XU_{XX}).
\label{eq:core63_U_diffusion}
\end{equation}
Because $2A+D=A+1$, the axial pressure gradient
has the same overall power of $q$:
\begin{equation}
\partial_zp^{(0)}
=
q^{-A-1}\mathcal Z_{-2A}\Pi.
\label{eq:core63_pressure_z}
\end{equation}
Collecting the leading terms,
the axial momentum residual is
\begin{equation}
\begin{aligned}
\mathcal F_U
={}&
\mathcal T_{-A}U
+V_0U_X
+U\mathcal Z_{-A}U\\
&+\mathcal Z_{-2A}\Pi
-2\nu(U_X+XU_{XX}).
\end{aligned}
\label{eq:core63_FU}
\end{equation}
Its physical prefactor is
$q^{-A-1}$.

Equations \eqref{eq:core63_FH}
and \eqref{eq:core63_FU}
display the nonlinear coupling
of the leading profiles.
The axial velocity determines
the radial transport $V_0$,
while the swirl determines
the pressure $\Pi$.
The two tangential momentum
relations must therefore be
considered together.

\paragraph{Annular momentum residuals.}

The construction selects $E$
and $U$ so that the retained
physical azimuthal and axial
momentum residuals,
$R_\theta^{(0)}$ and $R_z^{(0)}$,
can be represented as radial
divergences of annular stresses:
\begin{equation}
\begin{aligned}
R_\theta^{(0)}
&=
\frac1{r^2}\partial_r
(r^2T_{r\theta}),\\
R_z^{(0)}
&=
\frac1r\partial_r
(rT_{rz}).
\end{aligned}
\label{eq:core63_stress_divergence}
\end{equation}
Axis regularity gives the
integral representations
\begin{equation}
\begin{aligned}
T_{r\theta}(r,z,t)
&=
\frac1{r^2}
\int_0^r
s^2R_\theta^{(0)}(s,z,t)\,ds,\\
T_{rz}(r,z,t)
&=
\frac1r
\int_0^r
sR_z^{(0)}(s,z,t)\,ds.
\end{aligned}
\label{eq:core63_stress_integrals}
\end{equation}
At the retained order,
the azimuthal velocity residual
is related to the angular-momentum
residual by
\begin{equation}
R_\theta^{(0)}
=
\frac{q^{-h-1}}r\mathcal F_H.
\end{equation}
The residuals here are computed
from the retained leading
tangential terms; the complete
equations also contain axial
viscous contributions and
subsequent correction terms.

The stress representation places
important restrictions on the
profiles. The stresses must
vanish in the inner core and
outside the designated annulus.
This requires the corresponding
residuals to vanish in those
regions, together with radial
moment conditions that ensure
the integrals in
Eq.~\eqref{eq:core63_stress_integrals}
vanish beyond the annulus. The 
stresses must also satisfy
the sign and compatibility
conditions required for their
realization by oscillatory
velocity corrections. These
conditions are central to
the global embedding problem
examined in Secs.~7--8.

Thus the similarity ansatz
does not merely produce a
concentrating velocity field.
It produces coupled profile
equations whose residuals
must possess a very particular
structure if the singular
background is to admit a
smoothly forced global
completion.

\subsection{Vorticity structure and consistency of the leading-order balances}
\label{sec:core_vorticity_profiles}

We now use the similarity
profiles to verify the
vorticity hierarchy inferred
from the characteristic
scales in \S\ref{sec:physical_picture}. Unlike
the earlier scaling argument,
the calculation identifies
the profile derivatives
responsible for each component.
Throughout, we consider only
the leading-order axisymmetric
background. Using the cylindrical
vorticity identities of
Eq.~\eqref{eq:axisym-vorticity},
the differentiation operators
of Eq.~\eqref{eq:core63_operators},
and the similarity ansatz,
we obtain
\begin{equation}
\omega_r^{(0)}
=
-q^{-1}\mathcal Z_{-A}E,
\qquad
\omega_z^{(0)}
=
q^{-1-h}H_X,
\label{eq:core_profile_omega_rz}
\end{equation}
where $H=\sqrt{2X}\,E$.
The radial component measures
axial variation of swirl,
while the axial component
is determined by its radial
distribution. For the azimuthal component,
the two contributions can be
evaluated separately:
\begin{equation}
\begin{aligned}
\partial_z u_r^{(0)}
&=
q^{-1+h}
\frac{\mathcal Z_0V_0}{\sqrt{2X}},\\
\partial_r u_z^{(0)}
&=
q^{-1-h}\sqrt{2X}\,U_X.
\end{aligned}
\label{eq:core_omega_theta_terms}
\end{equation}
Consequently,
\begin{equation}
\omega_\theta^{(0)}
=
q^{-1-h}
\left[
-\sqrt{2X}\,U_X
+
q^{2h}
\frac{\mathcal Z_0V_0}{\sqrt{2X}}
\right].
\label{eq:core_profile_omega_theta}
\end{equation}
The factor $q^{2h}$ displays
the asymptotic separation
between the two contributions.
For bounded regular profiles,
radial shear of axial velocity
dominates except where its
coefficient vanishes. Since 
$q\sim\tau$ in the
interior core, these expressions
recover
\begin{equation}
|\omega_r^{(0)}|
\sim\tau^{-1},
\qquad
|\omega_\theta^{(0)}|,
|\omega_z^{(0)}|
\sim\tau^{-1-h},
\label{eq:core_profile_vorticity_hierarchy}
\end{equation}
at the level of characteristic
magnitudes. Individual profile
coefficients may vanish, so
these are not pointwise lower
bounds.

The explicit formulas therefore
confirm the physical interpretation
developed in \S\ref{sec:physical_picture}: the dominant
azimuthal vorticity arises from
radial shear of axial transport,
while the axial component is
generated by radial variation
of swirl. The dominant balances are
consistent with the same scaling.
For $i=\theta,z$, the leading
vorticity amplitude is
$q^{-1-h}$, giving
\begin{equation}
\partial_t\omega_i^{(0)},\quad
u_r^{(0)}\partial_r\omega_i^{(0)},\quad
u_z^{(0)}\partial_z\omega_i^{(0)},\quad
\nu\Delta_r\omega_i^{(0)}
=
O(q^{-2-h}),
\label{eq:core_profile_balance_order}
\end{equation}
where $\Delta_r$ denotes the
radial part of the appropriate
cylindrical viscous operator. 
Stretching and tilting can
occur at the same order.
For example,
\begin{equation}
\omega_r^{(0)}\partial_r u_z^{(0)}
=O(q^{-2-h}),
\qquad
\omega_z^{(0)}\partial_z u_z^{(0)}
=O(q^{-2-h}).
\label{eq:core_profile_stretching_order}
\end{equation}
Axial viscous diffusion is
smaller by $q^{2h}$, consistent
with its omission from the
retained profile residuals
\eqref{eq:core63_FH} and
\eqref{eq:core63_FU}.

These are leading-order
consistency estimates, not
an independent exact solution
of the unforced vorticity
equations. The profile
residuals need not vanish
in the transition region,
and their curls contribute
corresponding terms to the
vorticity equations.
The calculation nevertheless
establishes that the actual
similarity ansatz reproduces
the characteristic vorticity
hierarchy and radial--axial
viscous ordering identified
in \S\ref{sec:physical_picture}.

\subsection{What the leading-order construction achieves and what remains unresolved}
\label{sec:leading_core_synthesis}

The similarity formulation
provides a concrete mathematical
description of the concentrating
axisymmetric background.
The profiles $E$ and $U$
determine swirl and axial
transport, while incompressibility
and the leading centrifugal
balance determine the radial
flux $V_0$ and pressure $\Pi$.
The resulting velocity and
vorticity fields reproduce
the characteristic anisotropic
scales established in \S\ref{sec:physical_picture}.

The essential remaining
difficulty is that the
leading field is not an
exact solution of the
complete Navier--Stokes
equations. Its tangential
momentum residuals must
admit stresses with the
required support, moment,
and realizability properties.
Those stresses must then
be generated by oscillatory
velocity corrections while
preserving incompressibility,
finite energy, and smooth
external forcing.

The problem is therefore
not simply to construct
a singular concentrating
core, but to embed that
core within a globally
admissible flow. Section~7
examines the resulting
core--annulus--exterior
architecture, illustrated
in Fig.~\ref{Fig5}(b),
while \S\ref{sec:8} develops the
physical mechanism of
oscillatory momentum
transport that makes the
annular correction possible.

\section{The global embedding problem: core, annulus, and exterior}
\label{sec:global_embedding}

The preceding sections have established the physical
structure and leading-order equations of the concentrating
axisymmetric core. We now turn to the central global
challenge: embedding this singular background in a
finite-energy Navier--Stokes solution while maintaining
smooth external forcing. As the Gaussian model of
\S\ref{sec:kinematic_concentration_model} demonstrates,
unbounded velocity and vanishing kinetic energy are
kinematically compatible with incompressibility.
The more difficult requirement is dynamical:
the potentially singular momentum residual must
be canceled or reduced to a forcing that remains
smooth through the singular time.

The construction addresses this problem through
three interacting regions, illustrated schematically
in Fig.~\ref{Fig5}(b). The core contains the singular
concentrating dynamics, the surrounding annulus
supplies nonlinear momentum transport through
oscillatory velocity corrections, and the exterior
completes the globally finite-energy flow.
The annulus is therefore an active part of the
construction rather than merely a geometrical
transition layer. We examine the roles of these
regions before turning in \S\ref{sec:8} to an elementary
model of oscillatory momentum transport.

\subsection{The concentrating core}
\label{sec:global_core}

The concentrating core contains the singular dynamics
of the leading-order axisymmetric background.
As established in Secs.~5 and 6, its radial and
axial dimensions contract at unequal rates,
while azimuthal and axial velocities increase
without bound. The characteristic core energy
nevertheless tends to zero because the region
of intense motion shrinks sufficiently rapidly.
These features are illustrated in
Figs.~\ref{Fig5}(a) (concentrating core) and \ref{Fig5}(b) (global architecture).

The core retains recognizable elements of
classical stretched-vortex dynamics:
radial transport, axial motion, vortex
stretching and tilting, and viscous diffusion.
Unlike the steady Burgers vortex, however,
its spatial scales contract continuously,
its vorticity has dominant azimuthal and
axial components, and the radial viscous term
remains in the leading-order balance
while axial diffusion is asymptotically
weaker.

The essential limitation is that the
leading-order background is not an
independent solution of the complete
momentum equations. Its similarity
profiles must be selected not only
to generate the desired singularity,
but also to leave momentum residuals
that admit suitable corrections.
In particular, the azimuthal and
axial residuals must possess the
support and compatibility properties
derived in \S\ref{sec:core_coupled_profiles}.

Thus the core provides the local
singular mechanism, but not its
global realization. The latter
requires a surrounding region
capable of compensating the
remaining momentum imbalance.

\subsection{The annular transition region}
\label{sec:annular_transition}

The annulus is the region in which
the momentum imbalance associated
with the concentrating background
is compensated through additional
nonlinear transport. Its role is
more substantial than providing
a smooth connection between the
core and exterior.

To see why localization is difficult,
consider multiplying a concentrating
incompressible velocity field
$\bU(\bx,t)$ by a smooth
spatial cutoff $\chi(\bx,t)$,
equal to one in the core and zero
outside a surrounding region:
\begin{equation}
\widetilde{\bu}
=\chi\bU.
\label{eq:annular_cutoff}
\end{equation}
The truncated field is generally
not incompressible, since
\begin{equation}
\nabla\cdot\widetilde{\bu}
=
\nabla\chi\cdot\bU.
\label{eq:annular_cutoff_divergence}
\end{equation}
Moreover, the viscous term becomes
\begin{equation}
\Delta(\chi\bU)
=
\chi\Delta\bU +2\nabla\chi\cdot\nabla\bU
+\bU\Delta\chi.
\label{eq:annular_cutoff_laplacian}
\end{equation}
The unsteady and nonlinear terms
generate additional contributions
involving derivatives of $\chi$.
Because the background velocity
and its gradients become large
near the singular time, these
new terms need not remain bounded.
A smooth cutoff therefore does
not guarantee a smooth momentum
residual.

This calculation is illustrative:
the OpenAI construction does not
simply truncate an exact singular
solution. Instead, the leading
similarity profiles are chosen
so that their retained azimuthal
and axial momentum residuals
can be represented as radial
divergences of stresses supported
in the annulus. As derived in
\S\ref{sec:core_coupled_profiles},
\begin{equation}
\begin{aligned}
R_\theta^{(0)}
&=\frac1{r^2}
\partial_r(r^2T_{r\theta}),\\
R_z^{(0)}
&=\frac1r
\partial_r(rT_{rz}).
\end{aligned}
\label{eq:annular_stress_divergence}
\end{equation}
The stresses are not external
forces; they represent momentum
fluxes to be realized by
subsequent velocity corrections.

Their support, signs, and
amplitudes are constrained
by the background residuals.
In particular, the weighted
radial moment conditions of
\S\ref{sec:core_coupled_profiles}
ensure that the stresses
vanish outside the designated
correction region. The
oscillatory corrections must
also realize these stresses
while preserving exact
incompressibility and
finite energy.

The physical mechanism is
nonlinear momentum transport.
Non-axisymmetric velocity
oscillations can have zero
azimuthal mean while their
quadratic correlations remain
nonzero. Correlations between
radial and tangential velocity
fluctuations transport
azimuthal and axial momentum
across cylindrical surfaces,
allowing their divergences
to compensate the prescribed
background residuals.

Non-axisymmetry is therefore
introduced deliberately to
realize the required momentum
fluxes; it is not a consequence
of the core's anisotropic
concentration. The oscillations
do not primarily create the
singular core, but permit its
global dynamical completion.

The correction problem is
nevertheless considerably
more demanding than arranging
the desired quadratic
correlations. The oscillations
also generate unsteady,
advective, pressure, and
viscous contributions that
must be controlled. The
construction consequently
requires a coordinated
sequence of corrections,
rather than a single
oscillatory mode.

The annulus is thus an active
momentum-transport region.
Section~8 develops a simple
incompressible model that
makes its central nonlinear
mechanism explicit.

\subsection{The pure-swirl exterior flow}\label{sec:exterior_flow}

Beyond the active annular region, the local
OpenAI construction matches onto what is called the heat exterior.
This is an axially independent pure-swirl
flow of the form
\begin{equation}
\mathbf{u}=V(r,t)\mathbf{e}_\theta,
\qquad u_r=u_z=0.
\end{equation}
Incompressibility is satisfied automatically,
and the nonlinear centripetal acceleration
is balanced entirely by the radial pressure
gradient. The unforced Navier--Stokes equations
therefore reduce exactly to
\begin{equation}
\partial_t V=\nu\left(
\partial_{rr}V+\frac{1}{r}\partial_r V
-\frac{V}{r^2}\right),
\qquad
\partial_r p=\frac{V^2}{r}.
\end{equation}
Thus, despite the nonlinear pressure balance,
the azimuthal velocity evolves according
to a linear diffusion equation.

A familiar classical solution of this equation
is the Lamb--Oseen vortex,
\begin{equation}
V(r,t)=\frac{\Gamma_0}{2\pi r}
\left(1-e^{-r^2/(4\nu t)}\right),
\end{equation}
which describes the viscous spreading of
an initially concentrated vortex in the
absence of radial inflow or axial stretching.
The OpenAI construction employs a different
solution of the same equation, given by
\begin{equation}
V(r,t)=Cr^{-1-2h}
\mathcal{H}\left(\frac{4\nu\tau}{r^2}\right),
\end{equation}
where the heat factor
\begin{equation}
\mathcal{H}(Z)=
\frac{1}{\Gamma(1+h)}
\int_0^\infty e^{-v}v^h(1+Zv)^{-h}\,dv
\end{equation}
is constructed in Appendix A of the \citet{OpenAI2026}
paper. Since $\mathcal{H}(0)=1$, the exterior
velocity approaches the power law
$Cr^{-1-2h}$ at every fixed positive radius
as $\tau\to0$. For $h=0$, the solution reduces
to the classical potential vortex $V=C/r$.

\begin{figure*}[ht]
\centering
\includegraphics[width=\linewidth]{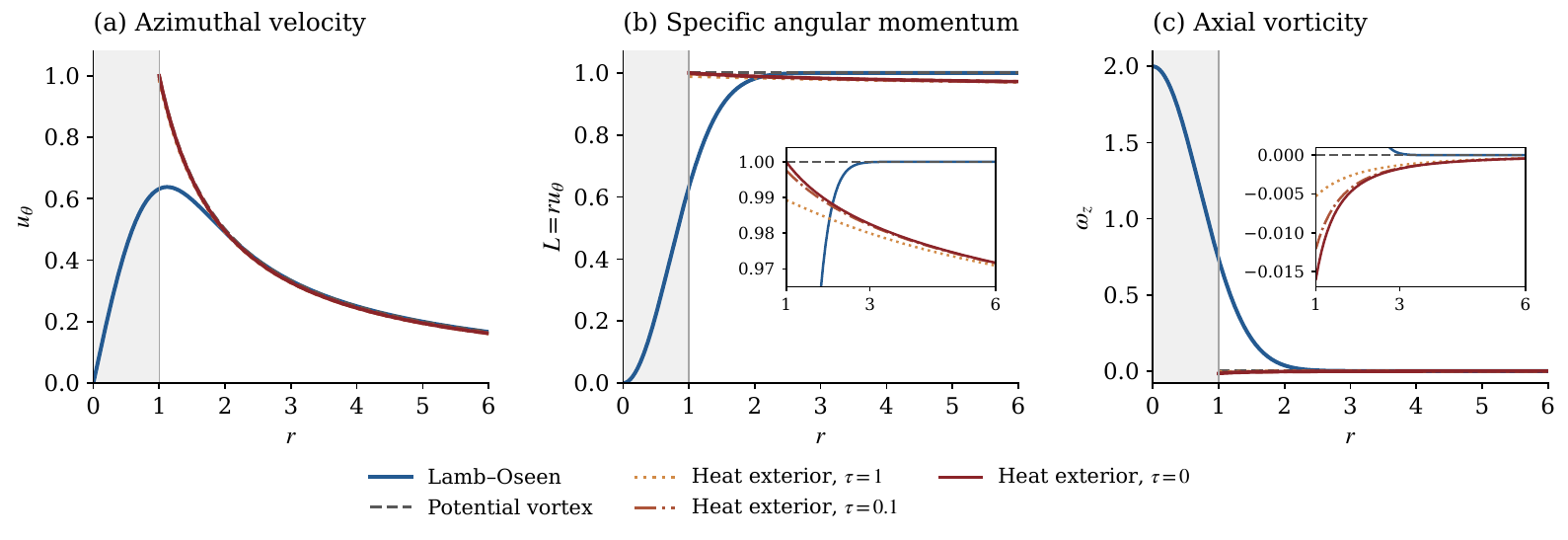}
\caption{\footnotesize 
\textbf{Comparison of classical pure-swirl vortex
solutions with the OpenAI heat exterior.}
(a) azimuthal velocity $u_\theta$,
(b) specific angular momentum $L=ru_\theta$,
and (c) axial vorticity $\omega_z$.
The OpenAI profiles are evaluated with
$h=0.008$ at successive values of the
remaining time $\tau=T-t$, including the
limiting profile at $\tau=0$.
The shaded region indicates an illustrative
inner region into which the exterior
solutions are not extended.
The insets resolve the decreasing angular
momentum and negative axial vorticity of
the heat exterior, in contrast to the
classical Lamb--Oseen vortex.
The potential vortex corresponds to the
limiting case $h=0$.
All quantities are expressed in normalized
units.
}
\label{FigPureSwirl}
\end{figure*}

Figure~\ref{FigPureSwirl} compares the
azimuthal velocity, specific angular momentum,
and axial vorticity of these three pure-swirl
solutions. Although their exterior velocity
profiles are quite similar, their angular
momentum distributions differ qualitatively.
For the Lamb--Oseen vortex, the specific
angular momentum $L=rV$ increases with radius,
whereas for the potential vortex it is constant.
In contrast, the terminal OpenAI exterior
satisfies
\begin{equation}
L(r,T)=Cr^{-2h},
\qquad
\omega_z(r,T)=-2hCr^{-2-2h}.
\end{equation}
Thus, for positive $C$, the exterior has
negative axial vorticity despite its positive
azimuthal velocity. This distinction persists
for arbitrarily small positive $h$.

The decreasing angular momentum also has
an interesting connection to the classical
Rayleigh criterion for centrifugal instability \citep{DrazinReid1981}.
The Rayleigh discriminant for the terminal
exterior profile is
\begin{equation}
\Phi(r)=\frac{1}{r^3}\frac{dL^2}{dr}
=-4hC^2r^{-4-4h}<0.
\end{equation}
The profile therefore lies on the unstable
side of the classical inviscid centrifugal
stability criterion, whereas the Lamb--Oseen
profile has a positive discriminant and the
potential vortex is marginal according to
this criterion. Although this observation
does not constitute a stability analysis of
the time-dependent viscous exterior (the Rayleigh criterion applies to steady inviscid rotating flows and axisymmetric perturbations), it
provides a classical fluid-mechanical context
for the rotational amplification mechanisms
exploited in the annular region.

The construction therefore connects a
nonlinear concentrating inner flow to a
linearly diffusing exterior through an active
region of nonlinear momentum transport.
Matching the inner and exterior profiles
requires not only smooth joining of the
velocity profiles but also compatibility
of several radial integral constraints
governing pressure, radial transport, and
momentum residuals. The heat exterior
satisfies the unforced momentum equations
exactly prior to the final spatial
localization.

The principal role of the pure-swirl heat exterior
 is to
ensure that the complete
solution satisfies the
requirements of finite
kinetic energy, exact
incompressibility, and
smooth external forcing. 
The vanishing energy of
the concentrating core
does not by itself
establish finite energy
for the full flow. The
total kinetic energy,
\begin{equation}
E(t)
=
\frac12\int_{\mathbb R^3}
|\bu(\bx,t)|^2\,dV,
\label{eq:exterior_total_energy}
\end{equation}
must also include the
annular corrections and
exterior velocity.
Their spatial decay and
regularity are therefore
essential. This distinguishes 
the recent construction from
the classical stretched-vortex
solutions of \S\ref{sec:Burgers}--\S\ref{BeyondBurgers}
whose imposed strain fields
extend indefinitely and
produce infinite energy.
The concentrating motion
must instead be localized
without destroying the
inner singular dynamics.

The heat exterior is not
dynamically independent
of the inner regions.
Incompressibility couples
the velocity field globally,
while pressure satisfies
the elliptic relation
\begin{equation}
-\Delta p
=
\partial_i\partial_j(u_i u_j)
-\nabla\cdot\bff,
\label{eq:exterior_pressure_poisson}
\end{equation}
where repeated indices
are summed. Thus the
pressure reflects the
complete spatial
organization of the
velocity and forcing,
even when the strongest
gradients are confined
to the core. Nor should the
core--annulus--exterior
decomposition be interpreted
as a strict separation
into different symmetry
classes. Although the leading
core background is axisymmetric and the oscillatory
corrections are concentrated
in the annulus,  the
complete corrected velocity
is not 
axisymmetric throughout.
The decomposition only identifies
the regions in which
different mechanisms
dominate.

The exterior 
provides the global
completion needed to
replace the infinite-energy
geometry of classical
stretched vortices.
Its compatibility with
the core and annulus
is part of the full
momentum-balance problem.

\subsection{The global embedding problem}
\label{sec:global_embedding_problem}

The three regions are not
independent solutions joined
together, but interdependent
parts of one velocity field.
Their compatibility is most
clearly understood through
the momentum residual
introduced in
Eq.~\eqref{eq:introduction_residual}.
The concentrating background
must be supplemented by
velocity corrections that
remove its singular residual
contributions while leaving
a smooth external force.

Write the complete velocity
schematically as
\begin{equation}
\bu =
\bU + \bw+\bv,
\label{eq:global_velocity_decomposition}
\end{equation}
where $\bU$ denotes
the axisymmetric background,
$\bw$ the non-axisymmetric
oscillatory corrections,
and $\bv$ the additional
corrections required to
preserve incompressibility
and control the remaining
errors. This is a schematic
decomposition rather than
a literal representation
of every stage of the
rigorous construction.

For clarity, first consider $\bu=\bU+\bw$.
The nonlinear advection term expands as
\begin{equation}
(\bu\cdot\nabla)\bu 
=
(\bU\cdot\nabla)\bU +(\bU\cdot\nabla)\bw
+(\bw\cdot\nabla)\bU +(\bw\cdot\nabla)\bw.
\label{eq:global_nonlinear_expansion}
\end{equation}
The first term belongs to
the concentrating background,
the middle terms describe
its interactions with the
oscillations, and the final
quadratic term supplies
the additional mean
momentum transport.

For divergence-free
$\bw$ with zero
azimuthal mean,
\begin{equation}
\left\langle
(\bw\cdot\nabla)\bw
\right\rangle_\theta
=
\nabla\cdot
\left\langle
\bw\otimes\bw
\right\rangle_\theta,
\label{eq:global_reynolds_stress}
\end{equation}
where the tensor divergence
and angular average are
understood in cylindrical
coordinates. In particular,
$\langle w_rw_\theta\rangle_\theta$
and $\langle w_rw_z\rangle_\theta$
describe radial transport
of azimuthal and axial
momentum. Their divergences
can compensate the
corresponding annular
residuals.

The central idea is to
use nonlinear interactions
within the velocity field
itself to cancel the
singular part of the
background momentum
imbalance. These correlations
are analogous to Reynolds
stresses in turbulence,
although the oscillations
here are deliberately
constructed rather than
generated by turbulent
fluctuations. The cancellation is not
automatic. The corrections
must satisfy the required
stress constraints while
their additional unsteady,
linear, nonlinear, and
viscous contributions
remain controlled.
The resulting velocity
must also retain exact
incompressibility and
finite energy.

The annular momentum-transport region itself
possesses a finer internal structure, consisting
of localized oscillatory pulses arranged on
successively smaller spatial and temporal scales
as the singular time is approached. An important
physical feature of these pulses is their
transient character. Initially, the disturbances
extract energy from the background shear and
grow, generating the quadratic correlations
needed for momentum transport. The shear also
progressively increases their radial wavenumber,
thereby enhancing viscous attenuation. Since
the characteristic viscous damping rate of a
disturbance with wavenumber $k$ is $\nu k^2$,
viscosity eventually dominates  and suppresses the disturbance.
The construction thus exploits viscosity not
only as a mechanism opposing singularity
formation, but also as a means of removing
the oscillations after they have performed
their momentum-transport function. 
 The generation of fine spatial scales
through differential rotation, followed
by their viscous attenuation, has a
classical counterpart in the strained
spiral-vortex models of \citet{Lundgren1982}
and the interacting Burgers vortices of
\citet{BuntinePullin1989}.
An important distinction is that in these
classical models the fine structures
develop through the evolution of the
vorticity field, whereas in the OpenAI
construction the hierarchy of disturbances
is deliberately organized to accomplish
a prescribed momentum transport.

As the core contracts, the required momentum
transport is maintained by introducing new
pulses on progressively finer scales. The
resulting hierarchy can therefore be interpreted
as a succession of transient amplification,
momentum redistribution, and viscous decay.
The detailed spatial and temporal organization
of these pulses also facilitates the control
of unwanted nonlinear interactions, while
additional corrections eliminate the remaining
singular contributions to the momentum
residual. Although the individual amplification
and decay processes have recognizable
fluid-mechanical interpretations, the necessity
of the full hierarchy appears to be tied to
the mathematical requirements of the particular
construction. Whether a simpler organization
of the oscillations could accomplish the same
momentum transport while preserving smooth
external forcing remains an open question.

The distinctive achievement
of the construction is
therefore the global
coordination of local
singular dynamics,
annular momentum transport,
and regular exterior
completion, with a
momentum residual that
remains smooth through
the singular time.

In the following section we isolate one
essential ingredient of this more elaborate
process: the generation of nonzero quadratic
momentum fluxes by zero-mean non-axisymmetric
velocity oscillations.

\section{Non-axisymmetric oscillations and annular momentum transport}\label{sec:8}

One of the most distinctive features of the recent
Navier--Stokes construction is the use of
non-axisymmetric velocity oscillations to generate
momentum transport in the annulus surrounding the
concentrating core. The underlying mechanism is
simple: a velocity perturbation can have zero
azimuthal mean while its quadratic correlations
produce nonzero mean momentum fluxes. We illustrate
this effect with an elementary, exactly incompressible
model, then show how the resulting fluxes can
compensate prescribed annular momentum residuals.
The substantially more difficult problem of
realizing the stresses required by the actual
singular background is considered at the end.

\subsection{A simple incompressible model of oscillatory flow}
\label{subsec:annular-model}

Consider a smooth, spatially localized
non-axisymmetric velocity perturbation
supported in a cylindrical annulus.
Choose smooth radial amplitudes
$a(r)$ and $b(r)$ supported in
$r_1<r<r_2$, with $r_1>0$,
and a smooth, compactly supported
axial envelope $g(z)$. Define
\begin{equation}
\Phi(r,\theta)=m\theta+kr,
\qquad
m\in\mathbb Z\setminus\{0\},
\quad k\ne0,
\label{eq:annular-model-phase}
\end{equation}
and introduce the vector potential
\begin{equation}
\bm A
=
\psi\bm e_z+\chi\bm e_\theta,
\qquad
\psi=a(r)g(z)\cos\Phi,
\quad
\chi=b(r)g(z)\cos\Phi.
\label{eq:annular-model-potential}
\end{equation}
The perturbation velocity is
\begin{equation}
\bw=\nabla\times\bm A,
\qquad
\nabla\cdot\bw=0.
\label{eq:annular-model-curl}
\end{equation}
Thus incompressibility holds
identically. Because the
potentials vanish near the axis
and outside their prescribed
supports, the Cartesian velocity
field is smooth and compactly
supported. Using the cylindrical curl
formula gives
\begin{equation}
\begin{aligned}
w_r
&=-\frac mr a(r)g(z)\sin\Phi
-b(r)g'(z)\cos\Phi,\\
w_\theta
&=-a'(r)g(z)\cos\Phi
+ka(r)g(z)\sin\Phi,\\
w_z
&=\left(b'(r)+\frac{b(r)}r\right)
g(z)\cos\Phi
-kb(r)g(z)\sin\Phi.
\end{aligned}
\label{eq:annular-model-velocity}
\end{equation}
The components contain both
envelope-gradient and
phase-gradient contributions,
producing a genuinely
three-dimensional perturbation. 
Define the azimuthal average
of a cylindrical component
$F$ by
\begin{equation}
\langle F\rangle_\theta
=
\frac1{2\pi}
\int_0^{2\pi}
F(r,\theta,z)\,d\theta.
\label{eq:annular-model-average}
\end{equation}
Since $m$ is a nonzero integer,
each velocity component has
zero azimuthal average:
\begin{equation}
\langle\bw\rangle_\theta
=\bm 0.
\label{eq:annular-model-zero-mean}
\end{equation}
The perturbation therefore
breaks axisymmetry without
changing the azimuthally
averaged velocity. Its
quadratic correlations,
however, need not vanish.

\subsection{Zero-mean oscillations and nonlinear momentum transport}
\label{subsec:zero_mean_transport}

The distinction between mean
motion and mean transport is
central to the annular mechanism.
Although the perturbation has
zero azimuthal mean, products
of its components can have
nonzero averages. A related
principle appears in classical
Stokes drift, where a wave
with zero Eulerian mean
velocity can produce a
nonzero second-order mean
particle displacement.
Stokes drift concerns
Lagrangian particle motion,
whereas the present mechanism
involves Eulerian quadratic
momentum fluxes.

\begin{figure*}[ht]
\centering
\includegraphics[width=\linewidth]{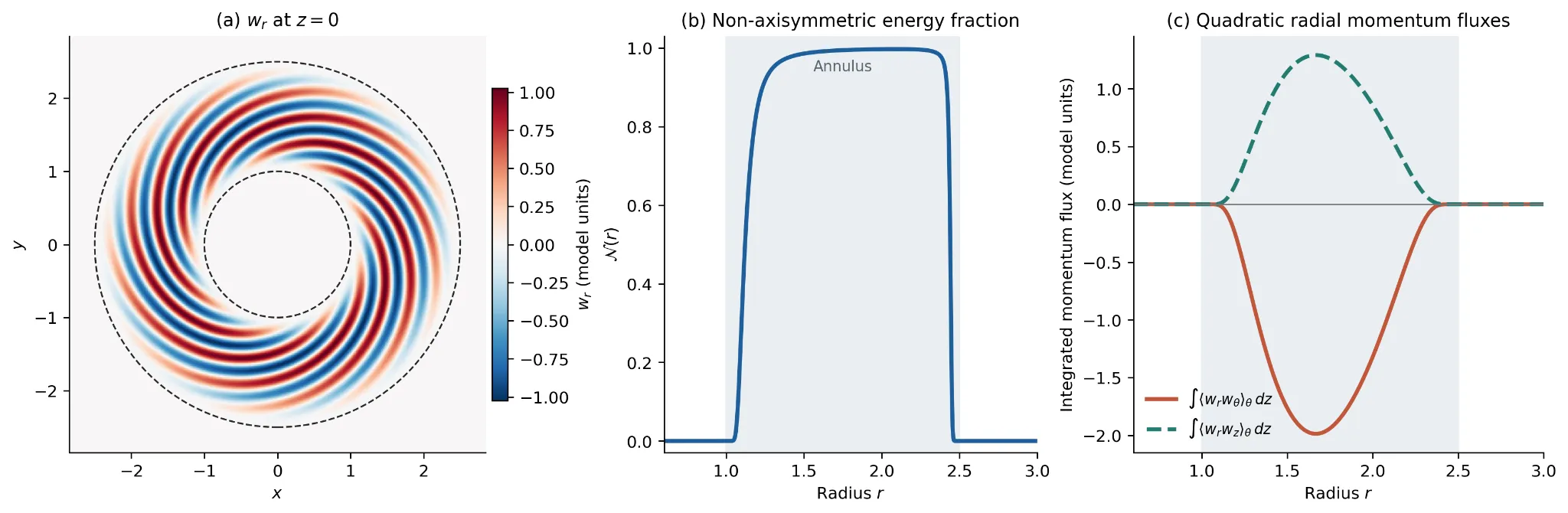}
\caption{\footnotesize 
\textbf{Non-axisymmetric oscillations and nonlinear
momentum transport in an incompressible model.}
(a) Horizontal cross-section of the radial
perturbation $w_r$, showing the spiral
pattern produced by
$\Phi=m\theta+kr$ within the
annulus (dashed boundaries).
(b) Radial distribution of the
non-axisymmetric Fourier energy
fraction $\mathcal N(r)$,
showing localization of the
oscillatory velocity.
(c) Axially integrated quadratic
momentum fluxes
$\int\langle w_rw_\theta\rangle_\theta\,dz$
and
$\int\langle w_rw_z\rangle_\theta\,dz$.
Both are nonzero despite the
vanishing azimuthal mean velocity.
The model uses $m=9$, $k=17$,
and $b(r)=0.65a(r)$, with
smooth compactly supported
radial and axial envelopes.
The figure illustrates the
momentum-transport mechanism,
not a numerical realization
of the OpenAI construction.
}
\label{Fig6}
\end{figure*}

For the velocity field
\eqref{eq:annular-model-velocity},
use
$\langle\sin^2\Phi\rangle_\theta
=\langle\cos^2\Phi\rangle_\theta=1/2$
and
$\langle\sin\Phi\cos\Phi\rangle_\theta=0$.
Direct multiplication yields
\begin{equation}
\begin{aligned}
\langle w_rw_\theta\rangle_\theta
&=-\frac{mk}{2r}a^2g^2
+\frac12ba'gg',\\[3pt]
\langle w_rw_z\rangle_\theta
&=\frac{mk}{2r}abg^2
-\frac12b\left(b'+\frac br\right)gg'.
\end{aligned}
\label{eq:model_exact_fluxes}
\end{equation}
Here primes denote derivatives
with respect to the corresponding
arguments. In a central axial interval
where $g=1$ and $g'=0$,
these reduce to
\begin{equation}
\langle w_rw_\theta\rangle_\theta
=-\frac{mk}{2r}a^2,
\qquad
\langle w_rw_z\rangle_\theta
=\frac{mk}{2r}ab.
\label{eq:model_central_fluxes}
\end{equation}
Thus the oscillations transport
both azimuthal and axial
momentum despite having no
mean velocity. The sign of
$mk$ determines the direction
of the first flux, while
the sign of $b/a$ determines
the relative direction of
the second. Axial localization does not
eliminate the net transport.
Since $g$ has compact support,
$\int_{\mathbb R}gg'\,dz=0$.
Consequently,
\begin{equation}
\begin{aligned}
\int_{\mathbb R}
\langle w_rw_\theta\rangle_\theta\,dz
&=-\frac{mk}{2r}a^2
\int_{\mathbb R}g^2\,dz,\\
\int_{\mathbb R}
\langle w_rw_z\rangle_\theta\,dz
&=\frac{mk}{2r}ab
\int_{\mathbb R}g^2\,dz.
\end{aligned}
\label{eq:model_axially_integrated_fluxes}
\end{equation}
The radially transported
momentum therefore remains
nonzero after axial integration. 
To quantify the localization
of the non-axisymmetric
velocity field, define the
radial Fourier energy fraction
\begin{equation}
\mathcal N(r)
=
\frac{
\displaystyle\int_{\mathbb R}
\langle|\bw|^2\rangle_\theta\,dz
}{
\displaystyle\int_{\mathbb R}
\left(
|\bU|^2 + \langle|\bw|^2\rangle_\theta
\right)\,dz
}.
\label{eq:annular_Fourier_fraction}
\end{equation}
Here $\bU$ is an
illustrative axisymmetric
background and $\bw$
is the zero-mean perturbation.
The fraction $\mathcal N(r)$
measures the non-axisymmetric
contribution to the
azimuthally averaged kinetic
energy at each radius and
vanishes outside the
annular support.
Figure~\ref{Fig6} illustrates
these properties. Panel (a)
shows the non-axisymmetric
spiral structure of $w_r$,
panel (b) shows its radial
localization through
$\mathcal N(r)$, and
panel (c) displays the
nonzero axially integrated
momentum fluxes.
For an axisymmetric background
supplemented by $\bw$,
the angularly averaged
quadratic momentum flux
contains the additional
tensor $\langle\bw\otimes
\bw\rangle_\theta$.
Here $\bw\otimes\bw$ denotes the
outer product of the perturbation velocity
with itself. In cylindrical components,
\begin{equation}
\bw\otimes\bw
=
\begin{pmatrix}
w_r^2 & w_rw_\theta & w_rw_z\\
w_rw_\theta & w_\theta^2 & w_\theta w_z\\
w_rw_z & w_\theta w_z & w_z^2
\end{pmatrix}.
\end{equation}
Azimuthal averaging acts on each entry of
this matrix. Although
$\langle\bw\rangle_\theta=0$,
the quadratic correlations generally do
not vanish. In particular,
$\langle w_r w_\theta\rangle_\theta$
and $\langle w_rw_z\rangle_\theta$
represent radial transport of azimuthal
and axial momentum, respectively.
Their radial divergences enter the
corresponding mean momentum equations
as shown below:
\begin{equation}
\frac1{r^2}\partial_r
\left(
r^2\langle w_rw_\theta\rangle_\theta
\right),
\qquad
\frac1r\partial_r
\left(
r\langle w_rw_z\rangle_\theta
\right).
\label{eq:model_cylindrical_flux_divergences}
\end{equation}
In a fully localized flow,
axial derivatives of other
stress components also
contribute. These expressions
identify the radial transport
mechanisms relevant to annular
stress compensation.

\subsection{How oscillatory momentum transport resolves the annular imbalance}
\label{sec:annular-imbalance}

We now connect the model
fluxes to the momentum
residuals of the concentrating
background. As derived in
\S\ref{sec:core_coupled_profiles},
the retained azimuthal and
axial residuals can be
represented as radial
stress divergences:
\begin{equation}
\begin{aligned}
R_\theta^{(0)}
&=\frac1{r^2}
\partial_r(r^2T_{r\theta}),\\
R_z^{(0)}
&=\frac1r
\partial_r(rT_{rz}).
\end{aligned}
\label{eq:annular_residual_recall}
\end{equation}
The stresses are supported
in the annulus and determined
by the background residuals.
Write the velocity schematically
as
\begin{equation}
\bu=\bU+\bw,
\qquad
\langle\bw\rangle_\theta=0,
\label{eq:annular_background_perturbation}
\end{equation}
where $\bU$ is
axisymmetric. Then
\begin{equation}
\left\langle
\bu\otimes\bu
\right\rangle_\theta
=
\bU\otimes\bU
+
\left\langle
\bw\otimes\bw
\right\rangle_\theta.
\label{eq:annular_quadratic_decomposition}
\end{equation}
The oscillations therefore
leave the mean velocity
unchanged while supplying
additional quadratic
momentum fluxes. Comparison with
Eq.~\eqref{eq:model_cylindrical_flux_divergences}
shows that the desired
leading-order cancellation
requires
\begin{equation}
\langle w_rw_\theta\rangle_\theta
\simeq-T_{r\theta},
\qquad
\langle w_rw_z\rangle_\theta
\simeq-T_{rz}.
\label{eq:annular_stress_cancellation}
\end{equation}
Here $\simeq$ denotes the
intended leading-order
stress matching, not an
identity satisfied by
our illustrative model. 
We can nevertheless demonstrate
an exact cancellation of
prescribed residuals using
the same incompressible field.
Let
\begin{equation}
I_g=\int_{\mathbb R}g(z)^2\,dz>0.
\label{eq:annular_axial_integral}
\end{equation}
The axially integrated
momentum fluxes are
\begin{equation}
\begin{aligned}
Q_\theta(r)
&=-\frac{mkI_g}{2r}a(r)^2,\\
Q_z(r)
&=\frac{mkI_g}{2r}a(r)b(r).
\end{aligned}
\label{eq:annular_integrated_fluxes}
\end{equation}
Their radial divergences are
\begin{equation}
\begin{aligned}
D_\theta(r)
&=\frac1{r^2}\frac{d}{dr}
\left(r^2Q_\theta(r)\right)
=-\frac{mkI_g}{2r^2}
\frac{d}{dr}\left(ra(r)^2\right),\\
D_z(r)
&=\frac1r\frac{d}{dr}
\left(rQ_z(r)\right)
=\frac{mkI_g}{2r}
\frac{d}{dr}\left(a(r)b(r)\right).
\end{aligned}
\label{eq:annular_explicit_divergences}
\end{equation}
Now prescribe the model
background residuals as
\begin{equation}
R_\theta^{\mathrm{model}}
=-D_\theta,
\qquad
R_z^{\mathrm{model}}
=-D_z.
\label{eq:annular_model_residuals}
\end{equation}
It follows identically that
\begin{equation}
R_\theta^{\mathrm{model}}+D_\theta=0,
\qquad
R_z^{\mathrm{model}}+D_z=0.
\label{eq:annular_model_cancellation}
\end{equation}
Thus the quadratic transport
generated by our zero-mean
oscillations exactly compensates
these prescribed radial
residual profiles.

\begin{figure*}[ht!]
\centering
\includegraphics[width=\linewidth]
{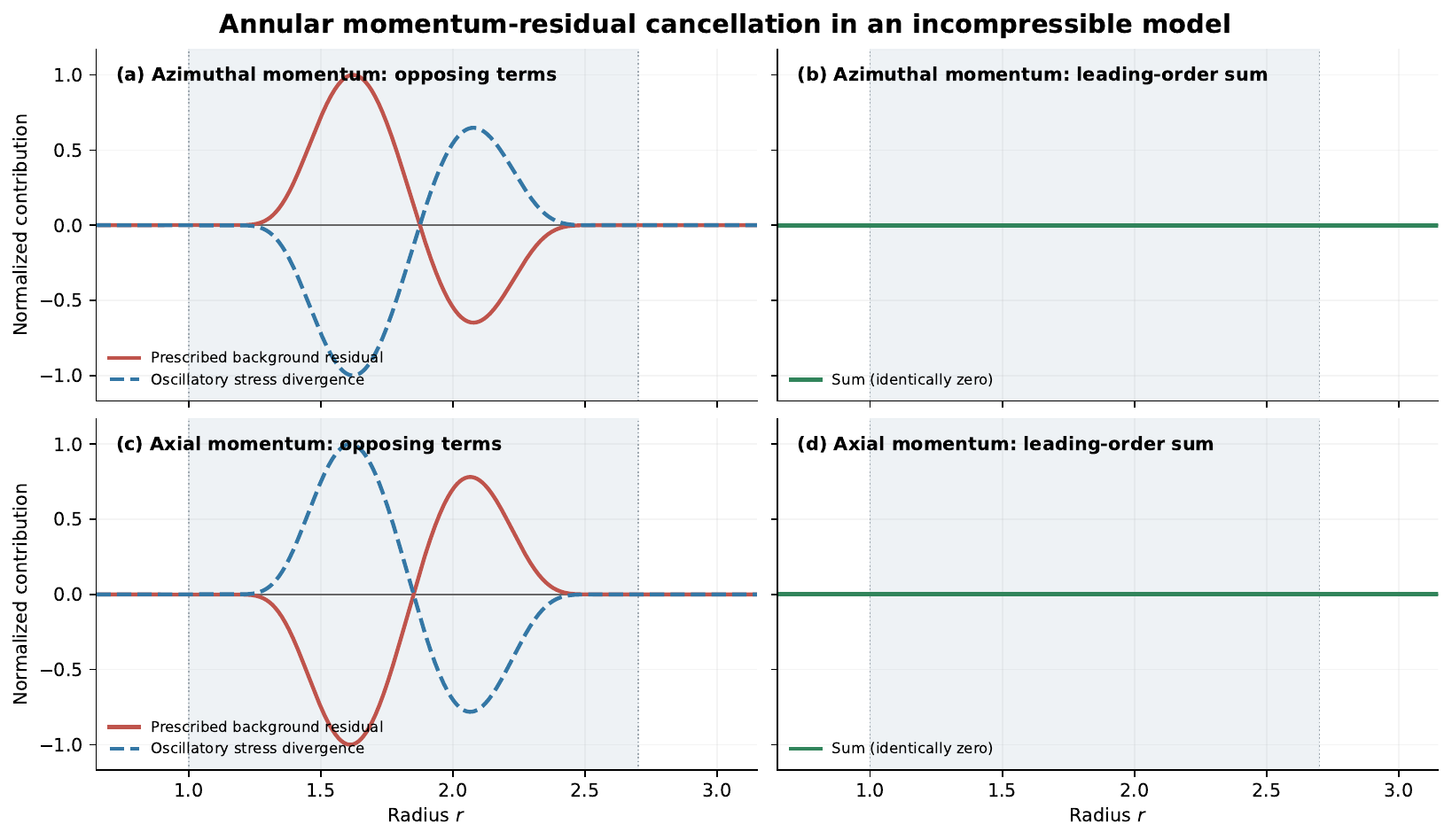}
\caption{\footnotesize 
\textbf{Cancellation of prescribed annular
momentum residuals by nonlinear oscillatory
transport in an incompressible model.}
Panels (a) and (c) show the
prescribed background residuals
(solid curves) and opposing
oscillatory stress divergences
(dashed curves) for azimuthal
and axial momentum.
Panels (b) and (d) show their
sums, which vanish identically.
The stresses are calculated
from the same incompressible
annular model as Fig.~\ref{Fig6},
and the residuals are prescribed
as their negatives.
The cancellation is exact by
construction for these selected
radially differentiated,
axially integrated contributions,
not for the complete
Navier--Stokes momentum residual.
}
\label{Fig7}
\end{figure*}

Figure~\ref{Fig7} illustrates
the cancellation. Panels
(a) and (c) compare the
background residuals with
their opposing oscillatory
stress divergences for
azimuthal and axial momentum,
while panels (b) and (d)
show the vanishing sums.
The direction of this calculation is important.
In our model, we prescribe the oscillatory velocity,
calculate its momentum fluxes, and then define
residuals that those fluxes cancel. In the OpenAI
construction, the problem is reversed: the
concentrating background determines the required
residual stresses, and the oscillations must be
designed to produce the opposing fluxes.
Moreover, cancellation of the selected integrated
radial contributions does not establish cancellation
of the complete momentum residual. Axial stress
divergences, unsteady interactions, pressure,
viscosity, and subsequent corrections must also
be controlled. As mentioned earlier, this mechanism is closely
related to the familiar Reynolds-stress transport
of momentum by velocity fluctuations in turbulent
flows; the distinctive feature here is that the
oscillations are deliberately engineered to
produce the stresses required by the construction.

A separate point concerns the origin of
non-axisymmetry. It is not generated
spontaneously by anisotropic concentration
or by an instability of the axisymmetric
background. Instead, non-axisymmetric
corrections are deliberately introduced
to realize the required momentum transport.
Since the construction starts from zero
velocity, uniqueness of smooth Navier--Stokes
evolution implies that axisymmetric forcing
would preserve axisymmetry. The external
forcing must therefore also break
axisymmetry. Thus non-axisymmetry is an
engineered feature of this construction,
not an established requirement for
singularity formation.

\subsection{What the model explains and what remains mathematically difficult}
\label{sec:annular-model-limitations}

Our elementary model
demonstrates that smooth,
compactly supported,
non-axisymmetric velocity
oscillations can be
exactly incompressible
and have zero azimuthal
mean while transporting
azimuthal and axial
momentum through their
quadratic correlations.
It also illustrates
how the divergences of
these fluxes can cancel
prescribed annular
momentum residuals.

The full construction requires substantially more. 
The stresses must
have the appropriate
signs, magnitudes,
spatial dependence,
and support to compensate
the residuals of the
actual concentrating
background. The
oscillations must also
remain compatible with
viscosity, incompressibility,
and finite energy. 

The OpenAI construction
addresses these difficulties
through localized
oscillatory pulses whose
amplitudes, frequencies,
and supports are carefully
organized. 
The detailed organization of these oscillatory
corrections and the associated residual estimates
is developed by 
\citet{LeiRen2026b}.
Their quadratic
interactions supply the
required leading momentum
transport, while transient
growth, viscous damping,
and subsequent corrections
control the remaining
errors. These additional
requirements distinguish
the rigorous construction
from the elementary
single-mode calculation.

The principal physical
lesson is that coherent
zero-mean fluctuations
can transport momentum
through nonlinear
correlations. In the
\citet{OpenAI2026} construction,
this mechanism allows
the annulus to play
an active role in
reconciling the
singular concentrating
background with the
global momentum balance.

\section{Implications for forcing and vortex dynamics}
\label{sec:physical_implications}

The preceding sections have examined the physical
mechanisms and mathematical structure of the recent
Navier--Stokes singularity construction. We now
consider its broader implications, particularly
the distinction between mathematically admissible
and physically natural forcing, the relationship
between energy injection and small-scale
concentration, and the continuing role of forcing
near the singular time. These questions are
relevant to interpreting the construction in
the context of turbulence, while recognizing
that a specially engineered singular solution
need not represent a naturally occurring
turbulent flow.

\subsection{Smooth forcing versus physically natural forcing}
\label{sec:physical_forcing}

A central feature of the recent OpenAI construction 
is that the external force
is smooth and compactly supported in space
and time, while the velocity becomes unbounded
at a finite time. The singularity therefore
cannot be attributed to an externally imposed
force that itself becomes singular. Smoothness,
however, does not establish that the force
represents a physically natural mechanism
for generating intense fluid motion.

As discussed in the Introduction and \S\ref{sec:global_embedding}
the construction follows an inverse approach:
the concentrating velocity field and its
corrections are designed so that the resulting
momentum residual remains smooth. The
non-axisymmetric oscillations are components
of the velocity field, not an externally
imposed oscillatory force. Their nonlinear
interactions compensate the singular
momentum residuals of the background. In 
conventional turbulence theory, forcing
is often prescribed independently of the
evolving flow and concentrated at relatively
large spatial scales. A simple idealization is
\begin{equation}
\bff(\bx,t)
=
F_0(t)\,
\bm F\left(\frac{\bx}{L}\right),
\label{eq:physical_large_scale_force}
\end{equation}
where $L$ is a fixed forcing length and
$F_0(t)$ is a bounded amplitude. In
periodic-domain turbulence models, an
even stronger restriction confines the
forcing to a fixed range of low wavenumbers:
\begin{equation}
\widehat{\bff}(\bm k,t)=0,
\qquad |\bm k|> k_f,
\label{eq:physical_bandlimited_force}
\end{equation}
with $k_f$ independent of time.

The OpenAI construction does not impose
such a spectral restriction. Nevertheless,
smoothness strongly constrains the
high-wavenumber content of the force.
For a smooth force with fixed compact
spatial support and uniformly bounded
spatial derivatives, its Fourier transform
satisfies, for every positive integer $N$,
\begin{equation}
|\widehat{\bff}(\bm k,t)|
\leq C_N(1+|\bm k|)^{-N},
\label{eq:physical_force_Fourier_decay}
\end{equation}
where $C_N$ can be chosen independently
of time under the stated uniform bounds
\citep{SteinShakarchi2003}. Thus the 
appearance of arbitrarily small
scales in the velocity field does not
imply that those scales are directly
excited by the external force. The
important distinction is not simply
between large-scale and small-scale
forcing, but between forcing prescribed
independently of the fluid response
and forcing designed together with
a particular singular evolution.

The construction therefore raises
a physical question that it does
not resolve: could comparable
concentration develop under a
simpler, independently specified
forcing mechanism? Answering this
would require understanding whether
the nonlinear fluid dynamics can
generate and sustain the necessary
concentrating structure without
the detailed engineering of the
present construction.

\subsection{The continuing role of forcing near the singular time}
\label{sec:forcing_near_singularity}

A further question is whether
the external force is needed
only to prepare the
concentrating flow, or must
continue to act as the
singular time approaches.
This distinction connects
the smoothly forced
construction to the
classical unforced
Navier--Stokes regularity
problem.

Suppose a smooth finite-energy
solution of the forced
Navier--Stokes equations
develops a singularity
at time $T$, but the
forcing vanishes identically
after some earlier time
$t_0<T$:
\begin{equation}
\bff(\bx,t)=0,
\qquad t_0\leq t<T.
\label{eq:forcing_terminal_zero}
\end{equation}
Then the velocity
$\bu(\bx,t_0)$
provides smooth,
divergence-free,
finite-energy initial
data for an unforced
Navier--Stokes evolution. Indeed, with
$s=t-t_0$ and
\begin{equation}
\bv(\bx,s)
=
\bu(\bx,t_0+s),
\label{eq:forcing_shifted_solution}
\end{equation}
we obtain
\begin{equation}
\begin{aligned}
\partial_s\bv
+(\bv\cdot\nabla)\bv
&=-\nabla q+\nu\Delta\bv,\\
\nabla\cdot\bv&=0,\\
\bv(\bx,0)
&=\bu(\bx,t_0).
\end{aligned}
\label{eq:forcing_shifted_unforced_NS}
\end{equation}
The shifted solution would
become singular at
$s=T-t_0$. Under the
corresponding admissibility
conditions, this would
provide a counterexample
to the global regularity
assertion in statement
(A) of the Clay Millennium
Problem \citep{Clay2006}.

The recent construction
does not establish that
its forcing can be removed
on a terminal interval
while preserving the
singularity. Moreover,
a force that becomes
arbitrarily small near
$T$ need not vanish
identically before $T$.
For example,
\begin{equation}
F(t)=
\begin{cases}
\displaystyle
\exp\left[-\frac1{(T-t)^2}\right],
& t<T,\\[2mm]
0,&t\geq T,
\end{cases}
\label{eq:forcing_flat_example}
\end{equation}
is smooth and vanishes
to all orders at $T$,
yet remains nonzero
for every $t<T$.
Thus smoothness through
the singular time does
not imply that the force
can be switched off
before singularity formation.

A separate issue is the
relative magnitude of
forcing within the
concentrating core.
Recall the vorticity
equation
\eqref{eq:vorticity},
in which the external
force enters through
$\nabla\times\bff$.
For the dominant
azimuthal and axial
vorticity components,
the characteristic
local evolution,
transport, stretching,
and radial diffusion
terms have magnitude
\begin{equation}
\mathcal B_{\rm core}
\sim\tau^{-2-h}.
\label{eq:forcing_terminal_core_balance}
\end{equation}
If the force remains
smooth with uniformly
bounded spatial derivatives
through $T$, then
\begin{equation}
|\nabla\times\bff|=O(1).
\label{eq:forcing_terminal_curl_bound}
\end{equation}
Consequently,
\begin{equation}
\frac{|\nabla\times\bff|}
{\mathcal B_{\rm core}}
=
O(\tau^{2+h})
\longrightarrow0.
\label{eq:forcing_terminal_relative_scale}
\end{equation}
Thus the direct vorticity
forcing is asymptotically
negligible relative to
the characteristic
singular terms in the
leading-order core balance.
The increasingly intense
local dynamics involve
nonlinear transport,
vortex stretching and
tilting, and viscous
diffusion rather than
a singular external
vorticity source.

This local asymptotic
comparison does not,
however, imply that
the forcing is dispensable.
The complete solution
must satisfy the momentum
equations throughout
space, including the
annular correction region
and exterior. A force
that is small relative
to the dominant local
vorticity terms may
remain essential to
the global momentum
balance and the precise
evolution of the
constructed solution. 
The distinction is
therefore between
local asymptotic
smallness and global
dynamical necessity.
The recent construction
shows, subject to
validation, that
singular velocity growth
can coexist with
smooth external forcing.
It does not show that
the singularity would
persist if the forcing
were removed.

Whether comparable
concentration can
develop after a finite
preparation interval,
or from suitable
initial data without
subsequent forcing,
remains an important
open question.

\section{Discussion of the OpenAI construction of singularities}\label{sec:discussion}

\subsection{Why is the construction so complicated?}

The  OpenAI construction provides an elaborate
example of how finite-time singular behavior can be
reconciled with incompressibility, finite kinetic
energy, and smooth external forcing. Our analysis
has identified the physical roles of its principal
ingredients, particularly anisotropic concentration
of the leading-order core and non-axisymmetric
momentum transport in the surrounding annulus.
Understanding what these ingredients accomplish,
however, raises a different question: why was this
particular architecture chosen, and could a
substantially simpler construction achieve the
same result?

Two features are especially noteworthy.
The first is the anisotropic concentration
of the core, with radial and axial length
scales proportional to $\tau^{1/2}$ and
$\tau^{1/2-h}$, respectively. This scaling
creates an asymptotic separation between
radial and axial gradients and viscous
diffusion. The resulting small parameter
$\tau^{2h}$ is exploited in the OpenAI
construction to organize the successive
corrections to the background flow, and 
the successive corrections create a nested structure.
Yet anisotropy is not required merely to
reconcile velocity blow-up with finite
kinetic energy, as the scaling arguments
of \S5 demonstrate.

The restriction $0<h<10^{-2}$ employed in
the OpenAI construction is considerably
stronger than the elementary energy and
dissipation requirement $h<1/6$.
Indeed, the construction of the background
profiles imposes further smallness conditions
on $h$ relative to other profile parameters
(see Lemma 3.7 and Appendix A of the
OpenAI paper \citep{OpenAI2026}). These conditions enter the
positivity and stress-cone inequalities
that ensure that the residual momentum
imbalance can subsequently be compensated
by the oscillatory disturbances.
The smallness of $h$ thus appears to reflect
the compatibility requirements of the
particular construction rather than an
intrinsic physical threshold for singularity
formation.

Our Gaussian model of \S5.4 reveals an
additional consequence of the chosen
scaling, namely its qualitative effect
on the scale-invariant $L^3$ velocity norm.
While classical isotropic similarity scaling
with an $L^3$ profile leaves this norm
bounded, even an arbitrarily small positive
parameter $h$ produces its divergence in
our model. This observation connects the
anisotropic scaling to classical
Navier--Stokes regularity theory and
provides a complementary perspective on
its mathematical usefulness. Whether this
particular scaling is essential to the
singular dynamics, or instead provides
the flexibility needed to satisfy the
compatibility conditions of the
construction, remains unclear. Could an
alternative approach employ isotropic
concentration with different velocity-amplitude
scaling, different spatial decay properties
of the similarity profiles, or a different
organization of the momentum residual?

The second feature is the deliberate introduction
of non-axisymmetric velocity oscillations in the
annular region. Their quadratic correlations
provide the momentum transport required to
compensate the residual stresses of the
concentrating background. Their usefulness
in this construction, however, does not
establish that non-axisymmetry is necessary
for singularity formation. One might ask
whether an entirely axisymmetric flow with
swirl could generate suitable momentum
correlations through a different class of
velocity corrections. Such an approach would
have to confront the constraints imposed by
the axisymmetric Navier--Stokes equations,
including known regularity results and
restrictions on angular momentum
\citep{Constantin2026,Kukavica2026}.
Identifying precisely where a simpler
axisymmetric construction encounters an
obstruction could itself provide valuable
mathematical insight.

These questions also expose a limitation
of our understanding of the construction.
Although the completed argument reveals
how its components work together, it
does not explain why this particular
combination was selected over potentially
simpler alternatives. We do not know
whether isotropic concentration,
axisymmetric corrections, or simpler
similarity profiles were explored and
rejected, or what obstructions may have
been encountered. Such information is
difficult to recover from an opaque
AI-assisted discovery process. Although
conventional mathematical papers also
rarely document every unsuccessful
approach, their authors can often
explain the reasoning behind key
choices and the obstacles encountered
along the way. 

More broadly, considerable progress has been made computationally in understanding 
how small-scale vortex structures organize themselves into sheets and other coherent 
configurations \citep{Pumir2021,McKeown2023,Kerr2025,Kerr2026}. Nevertheless, a 
fundamental understanding of the mechanisms governing the formation, evolution and possible 
progression toward singularity remains elusive. Increasingly powerful numerical 
simulations, particularly those enabled by exascale computing, provide valuable 
insights into these processes\,: see \citet{PKY2018,BPBY2019,BBP2020,SY2021,PKY2025,Jim2025}.
The challenge is to translate such insights
into a deeper mathematical understanding
of singularity formation, including the
obstacles identified in 
\citet{Constantin2026}.
Whether AI-assisted approaches can help
bridge this gap, and ultimately contribute
to resolving these questions, remains an
intriguing open possibility.

Understanding why a simpler approach
fails can  be  as valuable as understanding
why a more elaborate approach succeeds.
A transparent sequence of models,
in which dynamical constraints are
introduced progressively and the
resulting obstructions identified,
could provide a complementary route
to understanding Navier--Stokes
singularities. Our elementary Gaussian
model suggests one possible starting
point. Replacing its prescribed
profiles with more general evolving
functions and examining their momentum
residuals could reveal which combinations
of scaling, swirl, and meridional
circulation are compatible with
increasingly stringent dynamical
requirements. Even unsuccessful
attempts could help distinguish
essential mathematical constraints
from features specific to the
present construction.

\subsection{Toward dynamically generated singularities}

A different, more physically motivated
direction is to move beyond the inverse
design of a prescribed singular velocity
field. One could instead begin with a
smooth, finite-energy vortical flow
and apply an independently specified
force intended to excite its natural
dynamics. This forward approach is
closer to the traditional viewpoint
of fluid mechanics, in which the
evolution is determined by prescribed
initial conditions and external
influences. The question is whether
nonlinear interactions, instabilities,
or self-reinforcing vortex stretching
could produce singular concentration
as an emergent response. Although
this approach is particularly appealing
from a fluid-physical perspective,
establishing such behavior through
rigorous mathematical analysis has
proven exceptionally difficult.
This difficulty may help explain
the appeal of the inverse strategy
adopted in the recent construction,
which prescribes the singular behavior
and seeks to arrange the remaining
dynamics and forcing consistently.

One possibility is to select both
a nonzero initial velocity field
and an external force so that their
interaction promotes strong nonlinear
amplification. For example, forcing
might excite an instability of a
shear layer or vortex, or interact
constructively with an evolving
strain field. Such interactions
could generate increasingly intense
vorticity and progressively smaller
spatial scales. The central challenge
would be to establish that the
amplification continues toward a
genuine finite-time singularity
rather than saturating or being
suppressed by viscous diffusion.
The distinction from the inverse
construction is not simply the
presence of nonzero initial data,
but that the forcing is specified
independently of the singular
evolution it is intended to produce.

A possible starting point is the class of
highly symmetric vortex configurations
investigated in earlier numerical studies
\citep{Kida1985,Pumir1992,Grauer1998,Pelz1997,Pelz2001}.
Of particular interest is the reduced
vortex-filament model developed by 
\citet{Pelz1997}, in which interacting
vortex structures undergo a locally
self-similar collapse driven by mutually
reinforcing strain and vorticity
amplification. With $\tau = T -t$ as 
in \eqref{gcore1} the characteristic scaling
\begin{equation}
\ell\sim\tau^{1/2},
\qquad
U\sim\tau^{-1/2},
\qquad
\omega\sim\tau^{-1},
\end{equation}
is isotropic and dimensionally compatible
with finite-energy localization.
Although this reduced-model singularity
does not establish blow-up for the full
Navier--Stokes equations, it suggests
a possible starting point for a forward
investigation. In particular, one could
ask whether a smooth, independently
prescribed forcing, acting on a
finite-energy realization of such a
vortex configuration, might sustain
the mutually amplifying strain and
vorticity dynamics in the presence
of viscous diffusion.

Simply supplying energy to offset
viscous dissipation would not, however,
guarantee singularity formation.
The forcing would also need to support
the geometrical organization and
nonlinear feedback responsible for
the concentration of vorticity.
Moreover, known restrictions on
classical self-similar Navier--Stokes
blow-up imply that a successful
viscous construction could not
simply reproduce a self-similar
profile excluded by existing
regularity results. These challenges
highlight the distinction between
identifying a plausible physical
mechanism for vortex concentration
and establishing a genuine
finite-time singularity.

The generalized Gaussian and
Pelz-inspired approaches therefore
suggest two complementary directions
for future investigation. The former
begins with a simple kinematic model
of concentration and progressively
introduces the dynamical constraints
of the Navier--Stokes equations.
The latter begins with an organized
vortex configuration and asks whether
its nonlinear evolution can be driven
toward singular concentration.
One seeks a simpler and more
transparent inverse construction;
the other seeks a more physically
natural forward mechanism.
Neither approach is guaranteed
to succeed, but both offer
opportunities to identify the
mathematical and physical obstacles
that must be overcome.

\subsection{Singularity formation from a control-theoretic perspective}
\label{sec:singularity_control}

The distinction between inverse and forward
approaches to singularity formation suggests
another interpretation of the recent construction,
namely as an infinite-dimensional control problem.
Such formulations are well established in the
mathematical theory of fluid-flow control
\citep{Fursikov2000}. Here, the velocity field
is the state, the external forcing is the control,
and the unusual objective is to steer the system
toward finite-time loss of regularity while
maintaining finite kinetic energy and a smooth
external force. This contrasts with conventional
control objectives, which typically involve
stabilization or steering toward prescribed
regular states.

Viewing the velocity field at each time as an
element of an infinite-dimensional Hilbert
space of divergence-free vector fields,
the Navier--Stokes equations can be written
as the abstract evolution equation:
\begin{equation}
\frac{d\bu}{dt}
=
\mathcal N(\bu)+\mathcal P\bff,
\qquad
\bu(0)=0,
\label{eq:control_NS}
\end{equation}
where $\mathcal P$ is the Leray projection
onto divergence-free vector fields which 
eliminates the pressure gradient 
\citep{Fursikov2000}
\begin{equation}
\mathcal N(\bu)
=
-\mathcal P[(\bu\cdot\nabla)\bu]
+\nu\Delta\bu.
\label{eq:control_operator}
\end{equation}
Here we have used the fact that, on
$\mathbb R^3$, the Leray projection
commutes with the Laplacian and
$\mathcal P\Delta\bu=\Delta\bu$
for divergence-free $\bu$. The nonlinear evolution operator \(\mathcal N\) is defined on a suitable domain in the divergence-free Hilbert space and contains the unbounded Stokes operator, emphasizing the infinite-dimensional character of the control problem.

The inverse construction can then be
interpreted as a form of trajectory design:
a singular velocity evolution is prescribed,
and the remaining degrees of freedom are
organized so that the forcing required to
realize it remains smooth. The difficulty
is that an arbitrary singular trajectory
will generally require a singular control.
The achievement of the recent construction
is to arrange the nonlinear interactions
and momentum cancellations so that the
control remains regular even as the
velocity becomes unbounded.

This viewpoint raises questions about
the complexity and robustness of the
required control. For example, could
singularity formation be achieved with
a force having a simple spatial structure,
a prescribed temporal dependence, or
only a finite number of spatial modes?
One possible restriction would be
\begin{equation}
\bff({\bx},t)
=
\sum_{j=1}^{N}
a_j(t){\bm\phi}_j({\bx}),
\label{eq:control_finite_modes}
\end{equation}
where the $\bm\phi_j$ are fixed smooth,
divergence-free spatial fields and the
$a_j(t)$ are bounded, smooth control
amplitudes. Such a formulation would
replace an arbitrary space-time forcing
by a finite-dimensional family of
controls. Another question is whether
the singularity would persist under
small perturbations of the forcing
or initial conditions, or whether
its realization depends on exceptionally
precise control. The recent construction
does not establish general controllability
or robustness; it provides one particular
singular trajectory and its associated
smooth forcing, subject to validation
of the proof.

At the opposite extreme lies the unforced
initial-value problem on $\mathbb R^3$,
corresponding to the global regularity
question in statement (A) of the Clay
Millennium formulation. Here the only
freedom is the choice of a smooth,
divergence-free, finite-energy initial
velocity field. Once that field is
specified, the subsequent evolution
is governed entirely by the autonomous
Navier--Stokes dynamics, with no external
control available to steer the flow
toward singularity or counteract
viscous dissipation. This appears
considerably more restrictive than
the inverse forced construction,
where the forcing can be designed
throughout space and time to
accommodate the desired singular
evolution.

The absence of external forcing
does not, however, imply that
singularity formation would require
an increase in total kinetic energy.
For an unforced smooth solution
with sufficient spatial decay,
\begin{equation}
\frac{dE}{dt}
=
-\nu\int_{\mathbb R^3}
|\nabla\bu|^2\,d\bx
\leq0.
\label{eq:control_unforced_energy}
\end{equation}
Thus the available kinetic energy
decreases monotonically, but this
does not by itself preclude
increasingly intense localized
velocity or vorticity. As our
elementary Gaussian model
demonstrates kinematically,
unbounded velocity can coexist
with decreasing kinetic energy.
The much more difficult dynamical
question is whether nonlinear
transport and vortex stretching
can organize the available energy
into sufficiently intense
concentration to overcome viscous
smoothing without any external
steering.

The control-theoretic perspective
therefore suggests a hierarchy
of increasingly constrained
singularity problems, ranging
from freely designed smooth
forcing, through restricted
classes of admissible controls,
to the completely unforced
initial-value problem. This
hierarchy is conceptual rather
than a proven ordering of
mathematical difficulty, but
it provides a useful way to
formulate future investigations.
In particular, understanding
how much freedom in the forcing
is actually needed to produce
singularity may help bridge
the gap between the highly
engineered inverse construction
and the autonomous nonlinear
dynamics of the classical
Navier--Stokes problem.


\section{The recently announced unforced construction}
\label{sec:unforced_construction}

The recently announced construction of 
\citet{AB2026a} provides a striking
contrast with the OpenAI approach. Whereas the
latter begins with zero initial velocity and
employs carefully engineered smooth forcing
to produce finite-time singularity formation,
Alp\"oge and Buckmaster claim blow-up for the
unforced three-dimensional Navier--Stokes
equations, starting from smooth, finite-energy
initial data. Their result applies both to
$\mathbb R^3$, where the initial velocity is
compactly supported, and to the periodic
domain $\mathbb T^3$. If validated, it would
resolve the corresponding unforced regularity
questions in the Clay Millennium Problem \citep{Fefferman2006}.

The underlying similarity scaling dates back to
\citet{Leray1934}, who already considered
the possibility of finite-time blow-up through
a continuously self-similar velocity field.
The central ingredient is a discretely
self-similar solution of the form ($\tau = T-t$)
\begin{equation}
\bu_*(\bx,t)
= \tau^{-1/2}
\bm W\left(\log\frac{T}{\tau},
\frac{\bx}{\sqrt{\tau}}\right),
\label{eq:AB_similarity}
\end{equation}
where the rescaled velocity profile
$\bm W(s,\by)$ is periodic in
logarithmic time $s$, possibly up to a
spatial rotation:
\begin{equation}
\bm W(s+S,\by)
=
R\bm W(s,R^{-1}\by).
\label{eq:AB_periodicity}
\end{equation}
Here $S$ is the logarithmic period and
$R$ is an orthogonal transformation.
Unlike a continuously self-similar
solution, whose profile is stationary
in similarity coordinates, the rescaled
flow undergoes repeated cycles as its
characteristic spatial scale contracts.
The computed approximate profile is
non-axisymmetric and possesses a
nineteen-fold rotational symmetry,
with concentrated vorticity organized
into nineteen spiral arms. It contains
two wave patterns rotating in opposite
directions, each through an angle
$2\pi/19$ during one logarithmic period.
The rotation through $\pi/19$ after
half a period thus corresponds to half
an azimuthal wavelength. The particular
wavenumber 19 was reached through a
numerical continuation procedure
involving azimuthal wavenumbers initially
ranging from 14 to 20 (Appendix C of
\citet{AB2026a}). Whether this particular
wavenumber has a deeper dynamical
significance, or whether other rotational
symmetries could support analogous
singular solutions, remains unclear.

An interesting physical question concerns
the role of these counter-rotating wave
patterns in sustaining singular concentration.
Rather than seeking a stationary self-similar
profile, which is excluded under relevant
decay and regularity conditions, the authors
seek a periodic orbit of the rescaled
Navier--Stokes dynamics. In dynamical-systems
language, the singular profile corresponds
to a periodic orbit rather than a fixed point.
Each successive cycle in logarithmic time
reproduces the velocity structure, up to
rotation, on a smaller spatial scale and
with a larger physical amplitude. It would
be interesting to understand how the nonlinear
interactions between the counter-rotating
waves and the azimuthally averaged flow
sustain this repeated concentration and
amplification in the absence of external
forcing. The periodic organization of the
flow bears a suggestive resemblance to
classical parametric amplification mechanisms,
such as those associated with Craik--Criminale
waves \citep{Craik1986}, although no direct equivalence has
been established. Whether classical vortex
stability theory could shed light on the
selection of the azimuthal wavenumber and
the logarithmic period is an intriguing
open question.

The characteristic velocity and length
scales are proportional to
$\tau^{-1/2}$ and $\tau^{1/2}$,
respectively. The authors establish,
conditional on the existence of the
required similarity profile, the
blow-up rate
\begin{equation}
\|\nabla\bu(t)\|_{L^2}
\sim \tau^{-1/4}.
\label{eq:AB_gradient_blowup}
\end{equation}
The construction therefore produces
divergence of the velocity-gradient norm
while maintaining finite kinetic energy.
The associated similarity scaling also
implies unbounded velocity amplitudes
near the singularity.

The proof proceeds in two stages. First,
the authors show that a suitable
discretely self-similar solution can
be approached by solutions evolving
from smooth, finite-energy initial data.
A finite-dimensional adjustment of the
initial conditions controls exceptional
directions of the linearized evolution.
Second, the existence of the required
profile is addressed through a
computer-assisted argument. A numerically
computed approximate profile is
supplemented by explicit inequalities,
termed a certificate, whose verification
establishes the existence of a nearby
exact solution. At the time of writing,
the certificate has not been released
with the preprint, and the claimed
result awaits independent verification.

Another distinction concerns the norms in which
singularity formation is characterized. The OpenAI
construction explicitly produces unbounded velocity,
with characteristic growth $|\bu|\sim \tau^{-1/2-h}$ 
in its anisotropically concentrating core. By contrast,
the Alp\"oge--Buckmaster unforced result is formulated
in terms of the divergence of the velocity-gradient
or $H^{1}$-norm, $\|\nabla\bu(t)\|_{L^2}\sim \tau^{-1/4}$.
For incompressible flows with appropriate
boundary conditions, this norm equals the
$L^2$-norm of vorticity, so the latter
construction also entails unbounded enstrophy.
Its discretely self-similar scaling also
implies unbounded velocity, with characteristic
growth $\tau^{-1/2}$. Thus the distinction
is not between velocity and vorticity
singularities, but between the norms used
to establish blow-up and the geometrical
mechanisms through which concentration occurs.

The mathematical architectures of the
two constructions are thus markedly
different. In the OpenAI approach,
anisotropic concentration of an
axisymmetric core is sustained by
deliberately engineered non-axisymmetric
momentum transport, whereas in the
unforced construction the singular
dynamics are organized around a
discretely self-similar three-dimensional
velocity profile, with the required
evolution selected through the initial
conditions rather than external forcing.
Perhaps the broader lesson is that there
may be several distinct dynamical routes
to Navier--Stokes singularity formation.
Whether these constructions share deeper
mechanisms of vortex stretching, geometrical
alignment, and concentration, or represent
fundamentally different classes of singular
flows, remains an open question.
The possibility that other, perhaps simpler
and more physically transparent, singularity
mechanisms exist deserves serious
consideration.

\section{What does it all have to do with turbulence?}\label{sec:turbulence}

This construction of singularities raises related and important questions\,: how 
can increasingly intense motion develop on vanishingly small spatial scales in 
turbulence while the forcing remains smooth and the total kinetic energy remains 
bounded? Do structures of such intense activity have any connection to the 
Navier-Stokes singularities of the OpenAI construction? We present a few comments.


For context, we recall that a central question
in turbulence theory is how energy injected
at relatively large scales is transferred by
nonlinear interactions towards smaller scales,
where viscous dissipation becomes important
\citep{Frisch1995}. This classical picture
does not explicitly account for the role of
boundaries, which can introduce additional
mechanisms of vorticity generation and energy
transfer. Our discussion here is primarily
concerned with the dynamics of turbulence
in the absence of such boundary effects. For a smooth incompressible solution on $\mathbb R^3$, with 
sufficient decay at infinity, the kinetic-energy balance is
\begin{equation}
\frac{d}{dt}
\left(
\frac12\int_{\mathbb R^3}
|\bu|^2\,d\bx
\right)
=
-\nu\int_{\mathbb R^3}
|\nabla\bu|^2\,d\bx
+
\int_{\mathbb R^3}
\bu\cdot\bff\,d\bx.
\label{eq:physical_global_energy_balance}
\end{equation}
The first term on the right
is viscous dissipation,
while the second is the
rate of work done by the
external force. Nonlinear
advection redistributes
energy in physical and
spectral space but does
not create or destroy
total kinetic energy. For 
homogeneous turbulence,
or an appropriately defined
spectral decomposition,
the energy spectrum
$E(k,t)$ satisfies
\begin{equation}
\partial_tE(k,t)
=
T(k,t)-2\nu k^2E(k,t)+F(k,t),
\label{eq:physical_spectral_energy_balance}
\end{equation}
where $T(k,t)$ represents
nonlinear spectral transfer,
$2\nu k^2E(k,t)$ the viscous
dissipation, and $F(k,t)$
the spectral energy input
from forcing.
With the usual normalization,
\begin{equation}
\int_0^\infty T(k,t)\,dk=0,
\label{eq:physical_nonlinear_transfer_zero}
\end{equation}
expressing conservation of
total kinetic energy by
the nonlinear interactions. 

High-resolution experimental measurements of
turbulent energy dissipation \citep{SM1988},
and direct numerical simulations of intense
velocity gradients \citep{SSY2007} reveal
highly intermittent structures that can
resemble developing singularities.
For example, temporal records of energy
dissipation exhibit sharp, sparsely
distributed peaks, with the intermittent character
becoming increasingly pronounced as the
Reynolds number increases. 
The Navier-Stokes singularities constructed by OpenAI have the property that the largest velocity increases very strongly with respect to the smallest length scale. This is in contrast to the result from the standard Kolmogorov phenomenology, which states that the velocity scale increases as one-third power of the lengthscale. The multifractal phenomenology allows the H\"older exponent to vary between a maximum and a minimum value, but, to the best of our knowledge, the minimum value is always positive \citep{GV2026}.\footnote{In \citet{Chabra1991}, the authors showed that in one-dimensional cuts of intense three-dimensional events, one can formally observe negative dimensions. As the authors pointed out, this is a probabilistic result arising from the failure of one-dimensional cuts in capturing three-dimensional structures, and not to be interpreted as negative dimensions \textit{per se}.} This means that the inertial-range scaling of turbulence does not allow a scenario by which, on the average, the velocity increases as the scale shrinks. The same comment applies to dissipative range of scales, as well. 

However, the phenomenology just described is an average, not a transient, description. Instead of measuring H\"older exponents in the standard average sense, suppose one measured them locally. Could the situation correspond to an OpenAI singularity? These measurements have not been made as carefully as could be, but the best answer available from our unpublished measurements is this: At finite Reynolds numbers, these intense events remain regular, with their smallest
scales influenced by viscosity. Extrapolations toward infinite Reynolds number using multifractal and related scaling descriptions suggest the possibility of singular structures in an inviscid limit \citep{SM1988}. But the exponents never assume negative values in three dimensions.

The partial regularity theorem of \citet{CKN1982} establishes that the singular 
set of a suitable weak solution of the three-dimensional Navier-Stokes equations has zero one-dimensional 
parabolic Hausdorff measure in space-time. In physical terms, this places severe restrictions on the spatial 
and temporal extent of possible singular-like features in one-dimensional cuts, although, in principle, it 
could permit isolated singular events of the Navier-Stokes-type.  These genuine singularities, if they occur 
at all, are extremely rare events, whereas large but finite velocity gradients do occur throughout 
a turbulent flow. 
Thus, the precise relationship between extreme intermittent events and mathematical singularities 
remains a wide open and most interesting question \citep{Sreenivasan1997,DDII2026} especially as it would 
address the root cause of turbulence itself. One possibility is that some of these events reflect viscously
regularized versions of singular structures associated with the Euler equations --- see  
\citet{CET1994,DLS2009,DLS2013,Isett2018,BBT2025} --- for which recent mathematical developments provide 
additional motivation \citep{ABC2026b}.

The OpenAI construction, whose
singular behavior is concentrated
at a single spatial point at a
finite terminal time, is consistent
with the geometrical restrictions
of 
\citet{CKN1982}. In particular,
the anisotropically shrinking
core illustrates how increasingly
intense velocity and vorticity
can remain confined to a region
of vanishing spatial extent.
It would be interesting to
determine whether the particular
anisotropic scaling of this
construction is constrained by
the local energy estimates
underlying partial regularity,
or whether substantially
different concentration
geometries are possible.
The construction thus provides
an explicit proposed mechanism
for producing the highly
localized singular behavior
permitted by the general
regularity theory.

A few further comments are in order. 
Although finite-time singularities
concern exceptional solutions near 
particular times, their possible 
implications for turbulence should not be dismissed. 
The relationship between mathematical singularities and physical turbulence must be viewed within the broader distinction between the regularity of individual Navier–Stokes solutions and the statistical behavior of turbulent ensembles, as emphasized by 
\citet{SS2025}.
The two recent AI-assisted constructions,
despite their very different
mathematical architectures,
suggest ways in which nonlinear
vortex stretching and
concentration may overcome
viscous diffusion. How is
the local geometrical
organization required for
such amplification established
and sustained by the global
flow? Can the associated
mechanisms and scaling laws
be identified in high-resolution
simulations of three-dimensional
turbulence? Finally, could
extreme localized events,
even if rare, impose fundamental
limitations on the complete
numerical resolution of
turbulent flows, as discussed
in \citet{SS2025}?

\section{Conclusions}\label{Conclusions}

The significance of the recent AI-assisted
constructions may ultimately lie not only
in the singular solutions themselves, but
also in the questions they provoke.
The OpenAI construction illustrates how
anisotropic concentration, nonlinear
momentum transport, and finite-energy
localization can be reconciled within
the Navier--Stokes equations with smooth
external forcing. The Alp\"oge--Buckmaster
construction, by contrast, organizes
singular concentration through a
discretely self-similar evolution
without external forcing. Whether these
two approaches share deeper physical
mechanisms, and which of their respective
ingredients are essential, remain
fundamental questions.

It is striking that these two constructions,
despite their markedly different mathematical
approaches, each involve approximately
$750,000$ lines of Lean code. The scale
and complexity of their formal verification
underscore the value of identifying the
underlying physical mechanisms and placing
them within the broader context of classical
vortex dynamics. This has been the principal
aim of the present work. The constructions
should be viewed not as the final word on
Navier--Stokes singularities, but as an
invitation to explore alternative, perhaps
mathematically simpler and more physically
transparent, singular flows. Progress may
come as much from understanding why
seemingly natural alternatives fail as
from discovering new singular solutions.

The three-region architecture of the OpenAI
construction is reminiscent of classical
triple-deck theory, developed by \citet{KS1969}
and others, in which distinct dynamical
balances prevail in different regions of
the flow and are coupled through asymptotic
matching and interaction conditions.
The elementary models discussed here
provide possible building blocks for an
analogous approach: a concentrating
axisymmetric core, an active non-axisymmetric
momentum-transport region, and an exact
pure-swirl exterior. One might seek regional
expansions in appropriate powers of
$\tau=T-t$, exploiting the natural small
parameter $\tau^h$, with the relative
scales of the regions determined through
dominant balances, matching and solvability
conditions. The objective would be not
to construct an exact singular solution
of the Navier--Stokes equations, but rather
to develop a hierarchy of globally
finite-energy, incompressible approximate
solutions of increasing asymptotic accuracy.
A nonzero momentum residual at each finite
order would be accepted as an intrinsic
feature of the asymptotic description,
provided that it becomes progressively
smaller relative to the dominant momentum
terms as the singular time is approached.
Such an approach could reveal, order by
order, which physical mechanisms are
essential, where mathematical obstructions
arise, and whether the principal features
of singular concentration can be captured
within a simpler and more physically
transparent mathematical framework.
\noindent
\begin{bmhead}[Acknowledgements\,:]
OpenAI's ChatGPT was used to assist in synthesizing
and interpreting the mathematical construction
described in \citet{OpenAI2026}, developing
fluid-mechanical explanations of its underlying
mechanisms, and preparing schematic diagrams
from descriptive and hand-drawn sketches. It was also used
to assist in  checking calculations
associated with the illustrative model flows
developed in this paper. At the time of writing,
the mathematical proof presented in
\citet{OpenAI2026} has not undergone independent
human validation, and the Clay Mathematics
Institute continues to list the Navier--Stokes
Millennium Prize Problem as unsolved. PKN gratefully 
acknowledges financial support through the 
Guggenheim Foundation Fellows Program. 
KRS acknowledges NYU's continuing support 
of his research.
\end{bmhead}


\end{document}